\documentclass[11pt]{article}
\usepackage[T1]{fontenc}
\usepackage[utf8]{inputenc}
\usepackage{lmodern}
\usepackage{microtype}
\usepackage{amsmath,amssymb}
\usepackage{graphicx}
\usepackage{booktabs}
\usepackage{array,tabularx,ragged2e}
\usepackage{tikz}
\usetikzlibrary{arrows.meta,positioning}
\usepackage{caption}
\usepackage[numbers,sort&compress]{natbib}
\usepackage{arxiv}
\usepackage{url}
\usepackage[colorlinks=true,allcolors=blue]{hyperref}

\newcommand{\Description}[2][]{}

\hypersetup{pdftitle={End-Edge-Cloud Split Computing for LLMs, VLMs, VLAs, and Agentic AI: Systems, Orchestration, Challenges, and Emerging Directions}}
\begin{document}
\thispagestyle{plain}
\begin{center}
\rule{\textwidth}{2pt}\par\vspace{0.12in}
{\LARGE\bfseries End-Edge-Cloud Split Computing for \\LLMs, VLMs, VLAs, and Agentic AI: Systems, Orchestration, Challenges, and Emerging Directions\par}
\vspace{0.12in}\rule{\textwidth}{1pt}\par\vspace{0.22in}
{\normalsize
\textbf{Rajat Bhattacharjya}$^{1}$,
\textbf{Mike Heddes}$^{1}$,
\textbf{Sing-Yao Wu}$^{1}$,\\
\textbf{Pratyoy Das}$^{1}$,
\textbf{Hangyeol Jung}$^{2}$,
\textbf{Kapil Agrawal}$^{1}$,
\textbf{Hamidreza Alikhani}$^{1}$,\\
\textbf{Wenjun Huang}$^{1}$,
\textbf{Tamoghno Das}$^{1}$,
\textbf{Yuqiao Li}$^{1}$,
\textbf{Walaa Amer}$^{1}$,
\textbf{Yerin Cho}$^{3}$,\\
\textbf{Sitao Huang}$^{1}$,
\textbf{Nalini Venkatasubramanian}$^{1}$,
\textbf{Marco Levorato}$^{1}$,
\textbf{Nikil Dutt}$^{1}$\par}
\vspace{0.12in}
{\small
$^{1}$University of California, Irvine, USA\\
$^{2}$Korea Advanced Institute of Science and Technology (KAIST), Daejeon, South Korea\\
$^{3}$Yonsei University, Seoul, South Korea\\[0.04in]
Correspondence: \href{mailto:rajatb1@uci.edu}{\texttt{rajatb1@uci.edu}}\par}
\vspace{0.15in}
\end{center}

\begin{abstract}
The emergence of large language models (LLMs), vision-language 
models (VLMs), vision-language-action models (VLAs), and agentic 
AI is reshaping the design of intelligent systems across the 
end--edge--cloud continuum. While conventional split computing 
primarily distributes neural network computation across 
heterogeneous resources, foundation model-based systems expand 
this design space to encompass perception, reasoning, memory, 
planning, verification, and action execution. This expansion 
introduces new interdependencies among model architectures, 
computational resources, communication conditions, and 
application requirements, requiring joint decisions about model partitioning, functional
decomposition, and runtime orchestration. In this survey, we develop a unified taxonomy 
of end--edge--cloud split computing and examine the architectural 
and runtime mechanisms underlying collaborative LLM, VLM, VLA, 
and agentic systems. We analyze their trade-offs across 
computational placement, information representation, state 
management, communication, and execution coordination, 
highlighting how these trade-offs evolve from language generation 
and multimodal understanding to agentic reasoning and closed-loop 
embodied execution. Building on this analysis, we identify fundamental systems challenges and emerging research opportunities in adaptive decomposition and reasoning, semantic communication and distributed state, temporally consistent embodied execution, cross-layer co-design and resilient orchestration, and application-centric evaluation. This survey provides a 
systems perspective on the transition from distributed model 
inference toward adaptive hierarchical intelligence.
\end{abstract}



\section{Introduction}
\label{sec:intro}

The deployment of large language models (LLMs)~\cite{touvron2023llama2},
vision-language models (VLMs)~\cite{vlm_llava}, and
vision-language-action models (VLAs)~\cite{vla_rt2,vla_openvla}
is changing the computational requirements of mobile and embedded
systems~\cite{bhattacharjya2025avery,deep_edgepace,azimi2026cloudsplit,robot_offload}. Whereas conventional intelligent systems primarily execute task-specific perception and prediction workloads, foundation model-based applications increasingly combine perception, reasoning, memory, and decision-making. Agentic AI~\cite{agentic} further extends these capabilities through iterative reasoning, tool invocation, and interaction with digital and physical environments. The resulting workloads exhibit heterogeneous computational characteristics and often execute under strict memory, energy, communication, and response-time constraints~\cite{laskaridis2024consumeredgeai, kimura2024case}. For example, a mobile assistant may require access to information residing in a private device while relying on a larger model for reasoning; an autonomous vehicle (AV) may need to communicate task-relevant visual evidence over a variable wireless link; and certain mobile robots must continue to operate while remote inference is in progress~\cite{deep_minions,bhattacharjya2025avery,robot_asyncshield,robot_offload}. Entirely local execution can constrain model capability and interfere with other device workloads, whereas entirely remote execution introduces communication, queueing, and service-availability dependencies~\cite{deep_edgepace,azimi2026cloudsplit,dong2025edgeoffload}. This interplay motivates collaborative execution across the heterogeneous resources of the end--edge--cloud continuum.

Split computing has traditionally addressed the resource limitations of end devices by partitioning neural network computation across computing tiers~\cite{matsubara2022split,kang2017neurosurgeon,teerapittayanon2017ddnn, partner}. The choice of partition determines both the computation assigned to each tier and the intermediate information exchanged between them. Foundation models expand this design space in several ways. In LLMs, autoregressive generation introduces repeated dependencies across decoding steps and persistent key-value (KV) state, while speculative decoding enables collaboration between models
of different capabilities~\cite{llm_leviathan,llm_pipesd,serve_specedge}. In VLMs, modular visual encoders and language backbones create opportunities to distribute perception and reasoning and to communicate task-relevant visual representations rather than raw observations~\cite{yuan2025tofc,bhattacharjya2026freshlatent}. In VLAs, semantic understanding and action generation may be distributed across computational tiers, while their execution must be coordinated with the physical system~\cite{robot_actecc,robot_cloudedgevla}. Agentic workflows extend the unit of distribution to reasoning steps, subtasks, and tools whose dependencies may emerge during execution~\cite{deep_hybridflow,deep_edgewise,agent_ec2bench}.

These developments expose cross-layer interdependencies 
that cannot be captured through model partitioning alone. 
Moving visual encoding to an end device may increase or 
decrease the communication footprint depending on the 
intermediate representation; reducing the number of visual 
tokens may reduce both communication and downstream 
computation costs while discarding task-relevant evidence; 
and delegating a reasoning step to the cloud may necessitate 
the transfer or reconstruction of its execution context. 
For embodied systems, the utility of remotely generated 
outputs additionally depends on their timeliness relative 
to the evolving physical environment. 
EmbodiedIntentBench~\cite{robot_embodiedintent} demonstrates 
that higher perception recall does not necessarily translate 
into greater mission fulfillment when computation, 
communication, and observation opportunities are coupled. 
These interdependencies motivate cross-layer adaptive 
co-design~\cite{bhattacharjya2026crosslayer}, wherein 
computational placement, information representation, state 
management, and execution coordination across the 
end--edge--cloud hierarchy are jointly adapted according 
to resource availability, environmental dynamics, and 
application requirements.


Existing surveys have examined deep neural network (DNN) partitioning and early 
exiting~\cite{matsubara2022split,hao2026dnnsurvey}, collaborative 
LLM inference across heterogeneous computing 
tiers~\cite{li2025survey,chen2026survey,hu2026survey}, VLM 
deployment in edge networks~\cite{vlmedge}, and emerging 
edge-agent architectures~\cite{agrawal2026survey}. The 
expanding capabilities of foundation models and agentic AI 
introduce a broader systems design space in which the unit 
of distribution extends beyond neural network computation 
to encompass perception, reasoning, memory, planning, 
and action execution. This survey develops a unified 
perspective on end--edge--cloud split computing across 
LLMs, VLMs, VLAs, and agentic AI, examining how their 
distinct architectural and execution characteristics shape 
computational decomposition, information exchange, 
distributed state management, and runtime orchestration. 
Through this cross-workload synthesis, we identify common 
design principles, workload-specific trade-offs, and 
emerging opportunities for adaptive hierarchical 
intelligence across digital and physical environments.

The contributions of this survey are fourfold:
\begin{itemize}
\item \textbf{A unified taxonomy of end--edge--cloud split computing.} We characterize the design space through the granularity and functionality of distributed computation, placement, information interfaces, persistent state, and execution coordination.
\item \textbf{A workload-oriented synthesis of distributed intelligence systems.} We examine architectural and runtime mechanisms for LLMs, VLMs, VLAs, and agentic AI, identifying the computational dependencies that motivate distinct collaboration strategies.
\item \textbf{A cross-layer analysis of orchestration and evaluation.} We relate model characteristics, hardware resources, communication conditions, and runtime adaptation to system-level and application-level performance, including the costs of state movement and coordination.
\item \textbf{Research challenges and emerging directions.} We identify opportunities in adaptive decomposition and reasoning, semantic communication and distributed state, temporally consistent embodied execution, cross-layer co-design and resilient orchestration, and application-centric evaluation.
\end{itemize}

Section~\ref{sec:scope} establishes the scope and positioning of the survey, and Section~\ref{sec:taxonomy} develops the taxonomy. Sections~\ref{sec:language-functions}--\ref{sec:agentic} examine the four workload classes. Section~\ref{sec:evaluation} synthesizes cross-layer trade-offs and evaluation methods, followed by research directions in Section~\ref{sec:challenges} and conclusions in Section~\ref{sec:conclusion}.

\section{Background, Scope, and Related Surveys}
\label{sec:scope}

Research on distributed foundation models and agentic AI spans embedded systems, mobile computing, networking, machine learning, and robotics, which often define computing tiers, execution boundaries, and evaluation assumptions differently. This section clarifies our deployment terminology, traces the evolution from conventional split computing, and outlines our scope, methodology, and positioning relative to prior surveys.

\subsection{The End--Edge--Cloud Continuum}
The end--edge--cloud continuum offers resources that differ in proximity to the application, hardware capability, resource availability, and communication cost~\cite{weishong1}. The \emph{end} tier denotes devices where observations originate, user interactions occur, or physical actions are executed, including smartphones, cameras, wearables, and robot-mounted accelerators. The \emph{edge} tier denotes off-device infrastructure in proximity to these endpoints, such as gateways, access-network servers, and local workstations. The \emph{cloud} tier denotes remote computing infrastructure reached through a wider-area network. These are deployment roles rather than hardware classes: an NVIDIA Jetson mounted on a UAV is an end device, while a workstation serving it over a local network is edge infrastructure. Resource capability and network delay must still be established for the particular deployment~\cite{shenoy1}.

We consider end--edge, end--cloud, edge--cloud, and collaboration of all the three tiers. A system need not use every tier, and an input device does not constitute an inference partition merely by issuing a request. When the surveyed work does not specify the network location of a server, we describe the deployment as local--remote rather than inferring a cloud placement. This distinction is particularly important in robotics, where the term edge may refer to an onboard accelerator or a nearby GPU server.

\subsection{From DNN Partitioning to Distributed Foundation Model Execution}
The contemporary design space builds on earlier cloudlet-based edge offloading~\cite{satyanarayanan2009cloudlets,ha2014wearable}, collaborative DNN systems, and cloud robotics, which explored access to remote computation, data, and shared robotic knowledge~\cite{robot_cloudrobotics}. Neurosurgeon~\cite{kang2017neurosurgeon} profiles layer computation and intermediate data to choose a device--cloud cut. DDNN~\cite{teerapittayanon2017ddnn} distributes neural computation and early classifiers across tiers, while BottleNet++~\cite{shao2020bottlenetpp} learns a communication-efficient, channel-aware intermediate representation. These works and later offloading systems~\cite{yao2020deepcompressive,bin2024coacto} establish three complementary decisions: where to execute computation, whether further computation is necessary, and how to communicate the information required by the next stage. The survey by Matsubara et al.~\cite{matsubara2022split} provides a foundation for understanding their interaction.

Foundation models introduce additional forms of coupling. The autoregressive nature of many LLMs creates repeated cross-tier dependencies and growing inference state~\cite{park2026sail,li2025sled}. VLMs introduce modality-specific processing and task-dependent visual context; the same image can support multiple questions with different information requirements. VLAs connect model outputs to physical execution whose state may change during inference~\cite{ling2026timelyllm,bala2024ooda}. Finally, agents can construct new tasks, invoke external tools, and update memory during execution. A partition selected for a single feed-forward network thus addresses only a subset of the broader problem.

\subsection{Scope and Literature Review Method}
Our primary scope is inference-time collaboration and runtime orchestration across two or more computing tiers. We include structural partitioning, computational phase separation, model selection and escalation, distributed perception and action, collaborative reasoning, and distributed agent workflows. We distinguish systems that jointly execute a workload across tiers from those that route complete requests to alternative tiers. The latter are included as a complementary execution strategy and as a baseline for determining whether finer-grained collaboration is beneficial. Distributed training, datacenter-only serving, peer-only model hosting, and standalone device acceleration~\cite{abdel} are considered as enabling work, rather than evidence of cross-tier deployment, when they directly inform a hierarchical execution mechanism.

The review adopts a targeted, structured narrative approach. The initial literature collection used primary publication records, conference proceedings, author manuscripts, and preprint repositories, with supplementary searches extending the coverage of agentic systems and recent collaborative inference. Search concepts combined model-family and deployment terms with partitioning, speculative decoding, phase disaggregation, feature compression, cache management, asynchronous action execution, task delegation, and distributed agent workflows. We analyzed the resulting corpus along the dimensions in Section~\ref{sec:taxonomy}, distinguishing each proposed mechanism from the evidence used to evaluate it, including analytical modeling, simulation, trace replay, hardware profiling, network emulation, and physical deployment. 

\subsection{Positioning Relative to Existing Surveys}
The existing surveys in Table~\ref{tab:survey-comparison} address complementary parts of the design space. Li et al.~\cite{li2025survey} examine cooperation between
small language models (SLMs) at the edge and cloud LLMs,
including inference and learning. Chen et al.~\cite{chen2026survey} focus on network-edge LLM deployment and resource management. Hu et al.~\cite{hu2026survey} organize collaborative LLM serving by optimization layers and discuss task partitioning, model collaboration, state, and hardware. Sharshar et al.~\cite{vlmedge} survey VLMs in edge networks, while Agrawal and Mayer~\cite{agrawal2026survey} focus on agents at the edge. Recent work by Sun et al.~\cite{survey_sun2026embodied} address model placement for embodied intelligence and include wireless testbed experiments. Kadam and Parsa~\cite{survey_kadam2026vla} organize VLA research around the model lifecycle. This survey organizes LLM, VLM, VLA, and agentic systems by
the functions distributed across the end--edge--cloud hierarchy
and examines how their information interfaces, state requirements,
and temporal dependencies shape placement and runtime coordination.


\begin{table}[t]
\caption{Comparison of representative surveys by 
research scope and organizing principles.}
\label{tab:survey-comparison}
\centering\small
\begin{tabular}{p{0.25\linewidth}p{0.31\linewidth}p{0.34\linewidth}}
\toprule
Reference & Primary scope & Organizing perspective \\
\midrule
Matsubara et al.; Hao et al.~\cite{matsubara2022split,hao2026dnnsurvey} & DNN split computing & Partitioning, early exit, optimization, toolchains \\
Li et al.~\cite{li2025survey} & Edge SLM--cloud LLM & Collaborative inference and learning \\
Chen et al.~\cite{chen2026survey} & Network-edge LLMs & Deployment and resource management \\
Hu et al.~\cite{hu2026survey} & Collaborative LLM serving & Algorithm, model, system, chip layers \\
Sharshar et al.~\cite{vlmedge} & VLMs at the edge & Model and network deployment \\
Agrawal and Mayer~\cite{agrawal2026survey} & LLM-based edge agents & Deployment, interaction, autonomy \\
Sun et al.~\cite{survey_sun2026embodied} & Collaborative embodied inference & Model placement and wireless execution \\
Kadam and Parsa~\cite{survey_kadam2026vla} & VLAs & Architecture, training, deployment lifecycle \\
\textbf{This survey}
& \textbf{End--edge--cloud LLM, VLM, VLA, and agentic execution}
& \textbf{Decomposition, interfaces, state, orchestration,
and application outcomes} \\
\bottomrule
\end{tabular}
\end{table}

\section{A Unified Taxonomy of End--Edge--Cloud Split Computing}
\label{sec:taxonomy}

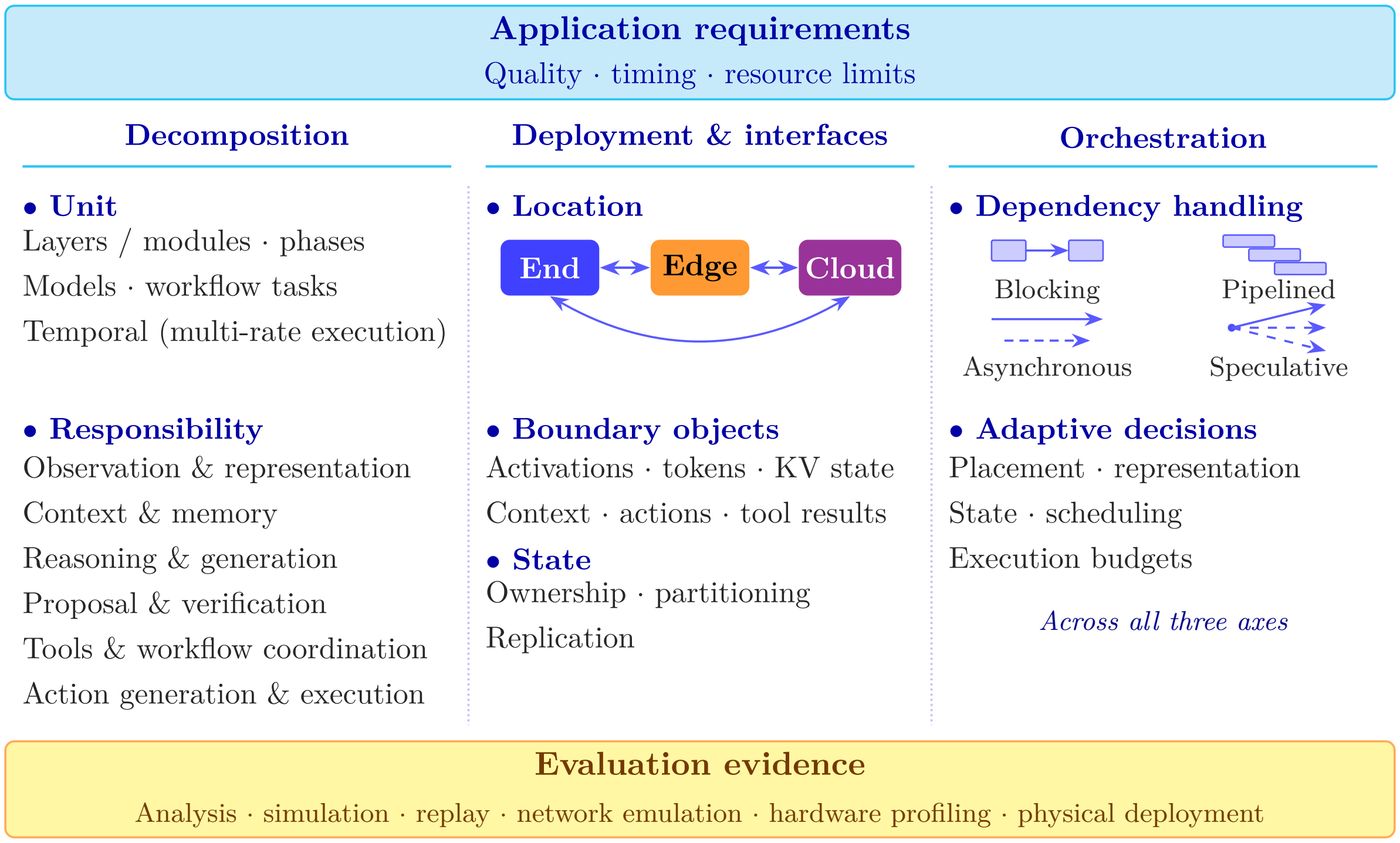
\begin{figure}[t]
\centering
\resizebox{0.95\linewidth}{!}{%
\begin{tikzpicture}[
    x=1cm,
    y=1cm,
    >=Stealth,
    tax heading/.style={
        font=\small\bfseries,
        text=blue!65!black,
        align=center,
        text width={}
    },
    tax subheading/.style={
        font=\small\bfseries,
        text=blue!65!black,
        anchor=north west,
        inner sep=0pt,
        outer sep=0pt,
        text width={}
    },
    tax body/.style={
        font=\small,
        text=black!85,
        anchor=north west,
        align=left,
        inner sep=0pt,
        outer sep=0pt,
        text width={}
    },
    tax tier/.style={
        rounded corners=3pt,
        minimum width=1.15cm,
        minimum height=0.65cm,
        font=\small\bfseries,
        inner sep=2pt
    },
    tax operation/.style={
        draw=blue!65,
        fill=blue!20,
        rounded corners=0.6pt,
        line width=0.5pt
    },
    tax connection/.style={
        draw=blue!65,
        line width=0.7pt,
        ->
    },
    tax mode/.style={
        font=\footnotesize,
        text=black!85,
        align=center
    },
    tax band/.style={
        rounded corners=3pt,
        minimum width=16.2cm,
        minimum height=0.95cm,
        inner xsep=0.2cm,
        inner ysep=0.12cm,
        align=center,
        text width={},
        line width=0.7pt
    }
]


\node[
    tax band,
    anchor=south,
    fill=cyan!20,
    draw=cyan!65,
    text=blue!65!black
] at (8.1,0) {
    {\bfseries Application requirements}\\[1pt]
    {\small Quality $\cdot$ timing $\cdot$ resource limits}
};


\coordinate (colA) at (0.20,-1.10);
\coordinate (colB) at (5.60,-1.10);
\coordinate (colC) at (11.00,-1.10);

\node[tax heading] at (2.70,-0.43)
    {Decomposition};

\node[tax heading] at (8.10,-0.43)
    {Deployment \& interfaces};

\node[tax heading] at (13.50,-0.43)
    {Orchestration};

\draw[cyan!65,line width=0.8pt]
    (0.20,-0.77) -- (5.20,-0.77);

\draw[cyan!65,line width=0.8pt]
    (5.60,-0.77) -- (10.60,-0.77);

\draw[cyan!65,line width=0.8pt]
    (11.00,-0.77) -- (16.00,-0.77);



\node[tax subheading] (unitHeading) at (colA)
    {$\bullet$ Unit};

\node[tax body] (unitBody)
    at ([yshift=-0.14cm]unitHeading.south west) {
    Layers / modules $\cdot$ phases\\[3pt]
    Models $\cdot$ workflow tasks\\[3pt]
    Temporal (multi-rate execution)
};


\node[tax subheading] at (colB)
    {$\bullet$ Location};

\node[
    tax tier,
    fill=blue!75,
    text=white
] (end) at (6.35,-1.95) {End};

\node[
    tax tier,
    fill=orange!80,
    text=black
] (edge) at (8.10,-1.95) {Edge};

\node[
    tax tier,
    fill=violet!80,
    text=white
] (cloud) at (9.85,-1.95) {Cloud};

\draw[<->,blue!65,line width=0.8pt]
    (end.east) -- (edge.west);

\draw[<->,blue!65,line width=0.8pt]
    (edge.east) -- (cloud.west);

\draw[<->,blue!65,line width=0.7pt]
    (end.south) to[bend right=30] (cloud.south);


\node[tax subheading] at (colC)
    {$\bullet$ Dependency handling};


\begin{scope}[shift={(12.15,-1.75)}]

    \draw[tax operation]
        (-0.65,-0.12) rectangle (-0.25,0.12);

    \draw[tax operation]
        (0.25,-0.12) rectangle (0.65,0.12);

    \draw[tax connection]
        (-0.25,0) -- (0.25,0);

    \node[tax mode] at (0,-0.48)
        {Blocking};

\end{scope}


\begin{scope}[shift={(14.85,-1.75)}]

    \draw[tax operation]
        (-0.65,0.04) rectangle (-0.05,0.18);

    \draw[tax operation]
        (-0.35,-0.12) rectangle (0.25,0.02);

    \draw[tax operation]
        (-0.05,-0.28) rectangle (0.55,-0.14);

    \node[tax mode] at (0,-0.48)
        {Pipelined};

\end{scope}


\begin{scope}[shift={(12.15,-2.65)}]

    \draw[tax connection]
        (-0.65,0.10) -- (0.65,0.10);

    \draw[tax connection,densely dashed]
        (-0.50,-0.15) -- (0.50,-0.15);

    \node[tax mode] at (0,-0.48)
        {Asynchronous};

\end{scope}


\begin{scope}[shift={(14.85,-2.65)}]

    \fill[blue!70]
        (-0.55,0) circle (1.3pt);

    \draw[tax connection]
        (-0.55,0) -- (0.55,0.27);

    \draw[tax connection,dashed]
        (-0.55,0) -- (0.55,0);

    \draw[tax connection,dashed]
        (-0.55,0) -- (0.55,-0.27);

    \node[tax mode] at (0,-0.48)
        {Speculative};

\end{scope}


\coordinate (secondRow)
    at ([yshift=-0.30cm]current bounding box.south);


\node[tax subheading] (respHeading)
    at (colA |- secondRow)
    {$\bullet$ Responsibility};

\node[tax body] (respBody)
    at ([yshift=-0.14cm]respHeading.south west) {
    Observation \& representation\\[3pt]
    Context \& memory\\[3pt]
    Reasoning \& generation\\[3pt]
    Proposal \& verification\\[3pt]
    Tools \& workflow coordination\\[3pt]
    Action generation \& execution
};


\node[tax subheading] (boundaryHeading)
    at (colB |- secondRow)
    {$\bullet$ Boundary objects};

\node[tax body] (boundaryBody)
    at ([yshift=-0.14cm]boundaryHeading.south west) {
    Activations $\cdot$ tokens $\cdot$ KV state\\[3pt]
    Context $\cdot$ actions $\cdot$ tool results
};


\node[tax subheading] (stateHeading)
    at ([yshift=-0.30cm]boundaryBody.south west)
    {$\bullet$ State};

\node[tax body] (stateBody)
    at ([yshift=-0.14cm]stateHeading.south west) {
    Ownership $\cdot$ partitioning\\[3pt]
    Replication
};


\node[tax subheading] (adaptiveHeading)
    at (colC |- secondRow)
    {$\bullet$ Adaptive decisions};

\node[tax body] (adaptiveBody)
    at ([yshift=-0.14cm]adaptiveHeading.south west) {
    Placement $\cdot$ representation\\[3pt]
    State $\cdot$ scheduling\\[3pt]
    Execution budgets
};

\coordinate (orchCenter) at (13.50,0);

\node[
    font=\footnotesize\itshape,
    text=blue!55!black,
    anchor=north
] at ([yshift=-0.30cm]orchCenter |- adaptiveBody.south)
    {Across all three axes};


\coordinate (contentBottom)
    at ([yshift=-0.18cm]current bounding box.south);

\coordinate (sepA) at (5.40,-1.00);
\coordinate (sepB) at (10.80,-1.00);

\draw[blue!25,densely dotted,line width=0.7pt]
    (sepA) -- (sepA |- contentBottom);

\draw[blue!25,densely dotted,line width=0.7pt]
    (sepB) -- (sepB |- contentBottom);


\coordinate (figureCenter) at (8.10,0);
\coordinate (footerTop)
    at (figureCenter |- contentBottom);

\node[
    tax band,
    anchor=north,
    fill=yellow!45,
    draw=orange!65,
    text=orange!45!black
] at ([yshift=-0.18cm]footerTop) {
    {\bfseries Evaluation evidence}\\[2pt]
    {\footnotesize
    Analysis $\cdot$ simulation $\cdot$ replay $\cdot$
    network emulation $\cdot$ hardware profiling $\cdot$
    physical deployment}
};

\end{tikzpicture}%
}

\caption{Taxonomy of hierarchical foundation model and agentic
execution. Decomposition identifies the unit and responsibility
of computation; deployment and interfaces identify its location,
boundary objects, and state ownership; orchestration captures
dependency management and adaptive decisions. The axes are
complementary rather than mutually exclusive system categories.}

\Description{A three-column taxonomy of hierarchical execution,
bounded by application requirements and evaluation evidence.
Decomposition identifies computational units, temporal
decomposition, and functional responsibilities. Deployment and
interfaces identify computing tiers, boundary objects, and
persistent state. Orchestration identifies blocking, pipelined,
asynchronous, and speculative execution, together with adaptive
runtime decisions.}

\label{fig:taxonomy-flow}
\end{figure}

A cross-tier system is characterized not only by the location of its models but by the computational units it distributes, the information exchanged between them, and the dependencies governing their execution. We organize these characteristics along three complementary axes: \emph{decomposition}, which determines the units and responsibilities of computation; \emph{deployment and interfaces}, which determine their placement and exchanges; and \emph{orchestration}, which determines how execution and state are coordinated and adapted. Application requirements and evidence are recorded separately to establish the objective and the conditions under which a mechanism is evaluated. Figure~\ref{fig:taxonomy-flow} summarizes these dimensions. Tables~\ref{tab:llm-mechanisms}--\ref{tab:agentic-mechanisms}
present workload-specific views of this taxonomy, emphasizing
computational decomposition for LLMs, information interfaces
for VLMs, temporal orchestration for VLAs, and workflow-level
decomposition and orchestration for agentic AI.

\subsection{Decomposition Granularity and Functional Responsibilities}
A decomposition specifies the unit at which execution can be assigned or coordinated. Structural decomposition separates tensor operations, layers, or modules within a model. Phase decomposition distinguishes computational stages such as prefill and decoding. Model-level collaboration assigns related computations to different models, including draft--target pairs or local--remote model selection. Workflow-level decomposition assigns subtasks, reasoning steps, tools, or agents. Temporal decomposition coordinates computations that execute at different rates, particularly in streaming and embodied applications.It is a coordination pattern that can coexist with structural, model, or workflow decomposition rather than an exclusive unit of partitioning.

Across these granularities, we distinguish six functional responsibilities (Table~\ref{tab:functional-taxonomy}). These categories describe the purpose of a computational operation rather than the model architecture implementing it. Observation and representation determine the evidence supplied to downstream computation. Context and memory construct and retrieve information required for future execution. Reasoning and generation transform available context into semantic outputs or plans. Proposal and verification produce candidates and evaluate their acceptability. Tool invocation and workflow coordination connect model outputs to external services and subsequent subtasks. Action generation and execution connect decisions to physical control and local correction. A single system can distribute several of these functions, and a function can itself be divided across multiple tiers.

\begin{table}[t]
\caption{Functional responsibilities and representative boundary objects. Examples illustrate a responsibility rather than an exclusive classification of a system.}
\label{tab:functional-taxonomy}
\centering\small
\begin{tabular}{p{0.24\linewidth}p{0.32\linewidth}p{0.34\linewidth}}
\toprule
Responsibility & Typical cross-tier interface & Representative systems \\
\midrule
Observation and representation & Images, crops, visual tokens, latents & TOFC~\cite{yuan2025tofc}, FreshLatent~\cite{bhattacharjya2026freshlatent} \\
Context and memory & Prompts, KV state, retrieved records & CE-CoLLM~\cite{llm_cecollm}, Venus~\cite{deep_venus} \\
Reasoning and generation & Activations, tokens, intermediate answers & SplitLLM~\cite{llm_splitllm}, PICE~\cite{deep_pice} \\
Proposal and verification & Candidate tokens, distributions, corrections & DSSD~\cite{llm_dssd}, PipeSD~\cite{llm_pipesd} \\
Tools and workflow coordination & Subtasks, tool calls/results, agent messages & HybridFlow~\cite{deep_hybridflow}, CORE~\cite{agent_core} \\
Action generation and execution & Task features, subgoals, action chunks & AsyncShield~\cite{robot_asyncshield}, ActECC~\cite{robot_actecc} \\
\bottomrule
\end{tabular}
\end{table}

\subsection{Deployment, Information Interfaces, and State}
Placement identifies the resources on which each computational unit executes. Fixed placements can simplify coordination; adaptive placements can respond to workload or network changes but introduce transition costs~\cite{ju2019deepsave}. The information interface determines what crosses each boundary, its direction, frequency, precision, and interpretation. A tensor can be transferred per decoding step, a visual feature per observation, and a task summary per agent delegation. Equal data volumes therefore need not impose equal communication costs, especially when synchronization rounds lie on the critical path.

State is related to, but distinct from, the interface. A KV cache is execution state tied to a model and token prefix, whereas a retrieved document or agent memory is semantic state with its own provenance and lifetime. A robot pose additionally has a temporal and spatial reference. The placement of state determines whether a consumer must fetch, reconstruct, synchronize, or invalidate it. State may be replicated, partitioned, or held by a single owner. Consequently, placement changes cannot be evaluated independently of the state needed by the destination. The semantic contract of an interface also matters: exact model execution, approximate model output, task-relevant evidence, and physically applicable guidance represent different requirements. A compact representation does not itself establish confidentiality or preserve downstream quality.

\subsection{Execution Coordination and Runtime Adaptation}
Distributed computations may be blocking, pipelined, asynchronous, or speculative. Blocking execution waits for a required result before proceeding; pipelining overlaps independent operations or requests; asynchronous execution decouples producers and consumers; speculative execution performs tentative work subject to acceptance or correction. These mechanisms are composable. For instance, speculative generation can be pipelined, and asynchronous action inference can use a blocking dependency within the remote model. A system's coordination mechanism should establish which operations can proceed, what state is authoritative, and how rejected or delayed outputs are handled.

Adaptation policies change one or more of these design dimensions in response to observed runtime conditions. Examples include adjusting a split point, selecting a compression rate, migrating a session, choosing a model, changing a draft length, delegating an agent step, or altering an action horizon. We characterize such policies by their observation signals, decision variables, decision timescales, and reconfiguration overhead. This distinction separates a static architectural choice from a runtime policy operating on that architecture.

\subsection{A Common Systems Formulation}
To relate these dimensions, consider a workload represented at runtime by a dependency graph $G_t=(V_t,E_t)$, where $V_t$ contains computational units and $E_t$ contains data, state, or ordering dependencies. A placement $\pi_t:V_t\rightarrow\{\mathrm{end},\mathrm{edge},\mathrm{cloud}\}$ assigns units to tiers. Additional units can represent storage, tool execution, or network services when they lie on the execution path. For a fixed model partition, the graph is primarily derived from the model architecture and the unrolled inference process. For an agent, new dependencies may emerge from tool results and reasoning decisions. In an embodied application, new observations also depend on previous physical actions. The resulting dynamic dependency graph captures the evolution 
of computational, informational, and execution dependencies 
throughout hierarchical execution.

For a sequential execution path $P$, a first-order latency accounting model is
\begin{equation}
\begin{aligned}
T(P)={}&\sum_{v\in P}(q_v+c_v)
+\sum_{e\in P_{\mathrm{cross}}}\left(\sigma_e+\frac{S_e}{B_e}+d_e\right)\\
&+T_{\mathrm{coord}}+T_{\mathrm{switch}},
\end{aligned}
\label{eq:blocking-cost}
\end{equation}
where $P_{\mathrm{cross}}$ denotes dependencies along $P$ that
cross computing tiers, $q_v$ and $c_v$ denote queueing and
computation, and $\sigma_e$, $S_e$, $B_e$, and $d_e$ denote
(de)serialization time, payload size, effective throughput,
and other path delay, respectively.
Coordination and switching terms account for additional non-overlapping costs not already included in the preceding terms. Concurrent operations require critical-path and resource-contention analysis rather than summation over all units. The model exposes why exchanging a small payload repeatedly can be more expensive than a single larger state transfer.

Let $x_t=(\pi_t,r_t,m_t,s_t,b_t)$ describe placement, representation, memory management, scheduling, and execution budgets. These decisions define a policy $\mu$ conditioned on the system's observations. A conceptual objective is
\begin{equation}
\max_{\mu}\; \mathbb{E}[U_{\mathcal I}(\tau_\mu)]\quad\text{subject to}\quad \mathcal C_{\mathcal I}(\tau_\mu)\leq 0,
\label{eq:utility}
\end{equation}
where $\mathcal I$ denotes the application requirements,
$\tau_\mu$ is an execution trajectory induced by policy $\mu$,
$U_{\mathcal I}$ is application-specific utility, and
$\mathcal C_{\mathcal I}$ represents applicable resource,
timing, or quality constraints. Depending on the workload, a trajectory may be a single generated response, a stream of observations, an agent's multi-step task, or a physical mission. Table~\ref{tab:workload-dependencies} summarizes the
workload-specific dependencies and evaluation objectives
within this framework.

\begin{table}[t]
\caption{Workload-specific dependencies and evaluation
objectives within the unified taxonomy.
TTFT: time to first token; TPOT: time per output token.}
\label{tab:workload-dependencies}
\centering\small
\begin{tabular}{p{0.14\linewidth}p{0.29\linewidth}p{0.25\linewidth}p{0.21\linewidth}}
\toprule
Workload & Dominant dependencies & Representative state & Evaluation focus \\
\midrule
LLM & Autoregressive prefix, phase and verification dependencies & KV cache, accepted tokens & TTFT, TPOT, quality, goodput \\
VLM & Visual evidence, modality fusion, streaming arrival & Visual tokens, scene memory & Task quality, bytes, freshness \\
VLA & Physical feedback, action horizon, replanning & Pose, action history, task features & Task success, control timing \\
Agentic AI & Dynamic reasoning, tools, subtask dependencies & Plans, memory, tool outputs & Trajectory success, cost, recovery \\
\bottomrule
\end{tabular}
\end{table}

\section{End--Edge--Cloud Split Computing for LLMs}
\label{sec:language-functions}

\begin{figure}[t]
\centering
 \includegraphics[width=0.8\textwidth]{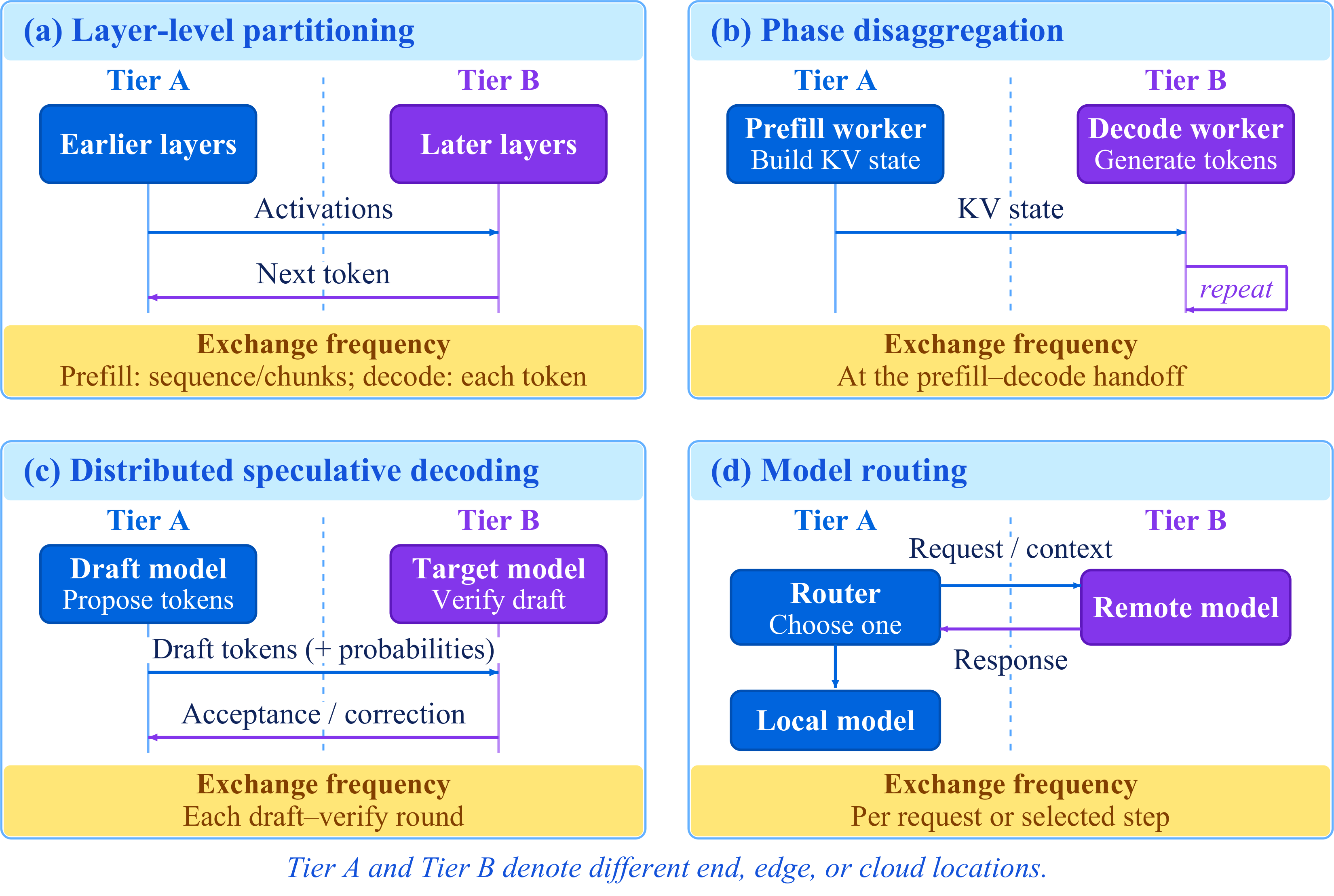}
\caption{Representative LLM collaboration mechanisms: layer-level partitioning, phase-level disaggregation and KV transfer, distributed speculative decoding, and model routing. The distinction lies in both the information exchanged and the frequency of cross-tier synchronization.}
\label{fig:language-paths}
\vspace{-3ex}
\end{figure}

The computational characteristics of LLM inference create a design space that extends beyond the distribution of model parameters. Prefill processes the input context and constructs execution state, whereas autoregressive decoding repeatedly generates tokens conditioned on the accepted prefix. The two phases exhibit different parallelism and memory-access characteristics. At each decoding step, model weights and accumulated KV state must be accessed, and a cross-tier dependency can introduce communication directly into the generation loop. Consequently, the primary design questions concern the distribution of model computation, the location and movement of inference state, and the selection or coordination of models with different capabilities. Figure~\ref{fig:language-paths} contrasts these mechanisms;
Table~\ref{tab:llm-mechanisms} compares representative systems.

\subsection{Structural Partitioning and Dynamic Model Placement}
A structural split allows an end or edge device to contribute computation without storing the complete model. For a boundary carrying $n$ token representations of hidden dimension $d$ at $b$ bits per element, the nominal payload is $ndb/8$ bytes before additional coding and protocol overhead. During prefill, multiple token representations may be transferred together; during decoding, the same boundary may be traversed for each new token. The resulting cost is determined by the split topology and transfer frequency as much as by the size of the resident model partition.

Early generative-model partitioning work such as $\Lambda$-Split~\cite{llm_lambdasplit} retains input and output processing near the user and offloads intermediate computation. SplitLLM~\cite{llm_splitllm} formulates computation allocation to maximize server throughput subject to resource and service constraints. These approaches illustrate different objectives: minimizing exposure of raw inputs or outputs is not equivalent to minimizing client latency or server load. Splitwise by Younesi et al.~\cite{llm_splitwise} exposes
partitioning at the granularity of transformer components
and uses a Lyapunov-assisted policy to adapt placement. Chen et al.~\cite{deep_mbrl} study wireless partition selection through model-based reinforcement learning, providing simulation-based evidence for adaptive configuration selection. EdgeShard~\cite{deep_edgeshard} jointly selects execution nodes and model shards, illustrating the role of heterogeneous devices; its peer-placement mechanism is also relevant beyond a strict tiered topology.

Partitioning interacts directly with model precision and representation coding. Sung et al.~\cite{llm_adaptivesplit} jointly consider segment precision, split location, and adaptive quantization of intermediate outputs. HAT~\cite{llm_hat} keeps the model's input and output submodels
on the end device and executes the intermediate layers on
a server. Hidden states are sent to the server for processing
and returned to the device for output generation. Its prompt chunking and speculative collaboration address the communication and execution overhead introduced by this topology.

Dynamic split selection also affects service batching. DySCo~\cite{llm_dysco} supports requests with different
device-side split points: the server advances them to a common
model depth and then batches execution of the remaining layers. The problem arises because different devices may contribute different amounts of computation before accessing the same server. Selecting a partition independently for each request can therefore improve its isolated latency while reducing aggregate GPU utilization. A placement policy must account for compatible resident weights, KV ownership, the cost of changing the split, and the resulting server scheduling opportunities.

\subsection{Phase Disaggregation and Distributed Inference State}
Prefill and decoding expose a different boundary from a layer cut.
Splitwise by Patel et al.~\cite{llm_splitwise_isca},
DistServe~\cite{llm_distserve}, and Mooncake~\cite{qin2025mooncake}
establish the value of separating phases and managing KV state
in datacenter serving. Across end--edge--cloud links, however,
the state transfer itself becomes a first-order cost.
For a conventional decoder-only transformer with $L$ cached
layers, sequence length $T$, $H_{\mathrm{kv}}$ key/value heads,
head dimension $d_h$, and $b$ bits per element, the approximate
uncompressed per-request KV footprint is
\begin{equation}
M_{\mathrm{KV}} \approx
\frac{2LTH_{\mathrm{kv}}d_hb}{8}
\quad \text{bytes}.
\label{eq:kv-size}
\end{equation}
This excludes allocator overhead, quantization metadata, and alternative cache architectures. The amount that must cross a boundary depends on the placement of cached layers and whether a compatible copy already exists. With a sufficiently long context, transferring state can dominate the benefit of moving decoding to a more suitable processor.

CE-CoLLM~\cite{llm_cecollm} addresses this dependency through asynchronous contextual upload and latency-aware early exit. Preparing the cloud before escalation can reduce the critical-path delay but consumes resources even when the local response is sufficient. SparKV~\cite{llm_sparkv} explicitly compares fetching cached KV chunks with computing them locally and overlaps the two operations. These mechanisms differ in the uncertainty they address: CE-CoLLM prepares for a possible remote execution path, whereas SparKV determines how compatible state should be materialized for local execution. The Unified AI Gateway~\cite{llm_gateway} considers routing and cache operations jointly through analytical simulation, linking these decisions at the service level.

Hardware heterogeneity adds phase-placement opportunities. HyCoInfer~\cite{llm_hycoinfer} assigns prefill to cloud GPUs and distributes decoding across GPUs and FPGAs, combining pipelined state transfer with adaptive KV compression. It illustrates the joint effect of accelerator specialization, service capacity, and communication. A more energy-efficient decoding engine need not reduce end-to-end cost if it requires large context transfer or becomes a queueing bottleneck. TandemServe~\cite{llm_tandemserve} instead targets prefill coordination in a layer-partitioned edge--cloud system, highlighting how activation transfer interacts with long prompts' variable compute cost.

State reuse is constrained by compatibility, not only availability. Production measurements of KV reuse~\cite{wang2025kvcachewild} motivate workload-aware cache management, while InfiniGen~\cite{lee2024infinigen} demonstrates selective KV fetching across a host--accelerator boundary. DroidSpeak~\cite{liu2026droidspeak} studies reuse across related model variants with selective recomputation; CacheSlide~\cite{liu2026cacheslide} addresses reuse when prompt-segment positions change. These enable, rather than directly demonstrate, wireless cache migration. CE-LSLM~\cite{deep_celslm} considers aligned intermediate states across heterogeneous cloud--edge models. Collectively, these studies distinguish cache availability from consumability: a state object may exist remotely yet be incompatible, costly to transform, or slower to fetch than recompute.

\subsection{Model Routing, Escalation, and Migration}
Instead of distributing a single model, a system may select among models according to the estimated difficulty of an input, the desired quality, and resource conditions~\cite{yang2023edgefm}. Hybrid LLM~\cite{llm_hybrid} and RouteLLM~\cite{llm_routellm} establish quality--cost-aware routing between models of different capabilities. Hierarchical deployment introduces additional constraints, since selecting a model also determines its network path, queueing time, and access to local context. A routing policy must therefore distinguish model suitability from execution-site suitability.

Yu et al.~\cite{deep_yurouting} consider multiobjective routing across edge and cloud instances, whereas Fang et al.~\cite{deep_fangrouting} exploit a local attempt to determine whether cloud assistance is necessary. The latter can use evidence unavailable before inference but may incur duplicated computation when a remote model restarts the task. Panteleaki et al.~\cite{llm_carbonroute} broaden routing objectives to include operational carbon for function-calling workloads. The appropriate choice depends on the application's objective and the boundary over which energy or emissions are measured.

Routing can also occur after generation has begun. DiSCo~\cite{deep_disco} schedules device--server text streaming and supports generation migration, requiring accepted-prefix and token-delivery consistency. She et al.~\cite{deep_tokenroute} selectively consult a remote model for critical tokens. These mechanisms introduce different communication frequencies and continuation costs: migrating an unfinished response differs from repeated remote consultation. Their effectiveness depends on routing-signal accuracy, context reconstruction cost, and the availability of a compatible continuation interface.

\subsection{Distributed Speculative Decoding}
Speculative decoding~\cite{llm_leviathan} accelerates autoregressive generation by proposing multiple tokens using a draft model and verifying them using a target model. Under the exact acceptance and correction procedure, the generated distribution can match that of the target model. Distributing the draft and target across tiers creates a distinct systems problem because each verification round may include network transfer, synchronization, and correction. If $K$ denotes the number of tokens committed in a completed round, its effective generation rate is $\mathbb{E}[K]/\mathbb{E}[T_{\mathrm{round}}]$ under a stationary repeated-round model; $T_{\mathrm{round}}$ includes the exposed drafting, verification, communication, and recovery costs. Maximizing draft length or draft speed alone need not maximize this rate.

One family of mechanisms reduces the cost of the verification interface. DSSD~\cite{llm_dssd} divides verification between device and edge to avoid repeated transmission of draft vocabulary distributions. PicoSpec~\cite{deep_picospec} uses sparse distribution transfer alongside overlapped drafting; quantize--sample--verify~\cite{deep_qsv} adapts precision and draft length. DISCO by Shin et al.~\cite{deep_shindisco}, distinct from
the DiSCo text-streaming scheduler~\cite{deep_disco},
reconstructs draft probabilities at the server using a replica of the draft model, exchanging a compact representation at the cost of extra remote computation and memory. AsymSpec~\cite{deep_asymspec} exploits directional asymmetry by separating a compact common exchange from richer correction information. These approaches trade transferred information against redundant computation and state. Their exactness properties depend on the acceptance and recovery protocol, not on compression alone.

A second family targets idle time and rejected work. PipeSD~\cite{llm_pipesd} pipelines drafting and transfer
and adjusts verification triggers. AceSpec~\cite{llm_acespec} constructs speculative state locally to reduce network-wide recovery stalls, while PipeSpec~\cite{deep_pipespec} enables asynchronous multi-model pipelining. FlexSpec~\cite{deep_flexspec} considers the compatibility of an edge draft with evolving cloud targets. SPADE~\cite{deep_spade} studies the reduction of cloud invocations. The common trade-off is between preparing work ahead of verification completion and spending device resources on potentially invalidated work.

The comparison by Lyu et al.~\cite{llm_distance} clarifies why distributed speculation is workload- and baseline-dependent: network round trips can eliminate the single-request advantage over co-located drafting and verification, even when delegating drafting increases capacity on a shared server. This distinction matters for serving systems, where an edge-assisted architecture can improve aggregate goodput without improving every individual response. The comparison must identify the availability of a verification interface, the accepted-token rate, the bidirectional traffic, the memory reserved for speculative states, and the baseline's use of speculative decoding.

\subsection{Multi-Request Serving and Runtime Orchestration}
When many devices use the same edge or cloud server, placement and communication decisions interact through queues and batch formation. SpecEdge~\cite{serve_specedge} combines continued edge drafting with server verification scheduling. ConfigSpec~\cite{serve_configspec} profiles draft configurations, including low-power devices, and uses a round-level model to select operating points. WISP~\cite{deep_wisp} couples draft control with interference-aware, service-level objective (SLO)-driven batching. These mechanisms target different parts of the shared serving problem: configuration selection, overlapping work, and admission or scheduling under contention. LMEdge~\cite{serve_lmedge} provides adjacent evidence on quality-of-service (QoS)-aware model and instance selection in edge clusters. LEDGE~\cite{llm_ledge} provides a simulation mechanism for examining distributed serving configurations without executing the model's tensor operations. Simulation accelerates design-space exploration, while deployment measurements remain necessary to quantify network and accelerator path costs.

Non-LLM workloads may also share local resources. EdgePace~\cite{deep_edgepace} studies deadline- and freshness-aware LLM scheduling on unified-memory devices alongside foreground sensing. The resulting interference affects split architectures that move drafting, encoding, or prefill to the endpoint. The cost of such work includes its impact on concurrent device services, not merely LLM latency.


\begin{table}[t]
\caption{Representative LLM mechanisms and the dependencies that govern their effectiveness. Adjacent datacenter or local mechanisms are identified explicitly in the text.}
\label{tab:llm-mechanisms}
\centering\small
\begin{tabular}{p{0.22\linewidth}p{0.30\linewidth}p{0.38\linewidth}}
\toprule
Mechanism & Representative systems & Principal systems trade-off \\
\midrule
Structural split
& SplitLLM~\cite{llm_splitllm}, HAT~\cite{llm_hat}, DySCo~\cite{llm_dysco}
& Activation traffic, split flexibility, batching \\

Phase/state placement
& SparKV~\cite{llm_sparkv}, CE-CoLLM~\cite{llm_cecollm}, HyCoInfer~\cite{llm_hycoinfer}
& KV movement versus recomputation, device capacity \\

Model routing
& Hybrid LLM~\cite{llm_hybrid}, RouteLLM~\cite{llm_routellm}, DiSCo~\cite{deep_disco}
& Quality, escalation cost, continuation state \\

Draft--verify
& DSSD~\cite{llm_dssd}, PipeSD~\cite{llm_pipesd}, AceSpec~\cite{llm_acespec}
&  Accepted tokens, round-trip time (RTT), discarded work \\

Shared serving
& SpecEdge~\cite{serve_specedge}, WISP~\cite{deep_wisp}, ConfigSpec~\cite{serve_configspec}
& Goodput, tail latency, interference \\
\bottomrule
\end{tabular}
\vspace{-4ex}
\end{table}

\paragraph{Synthesis.} LLM collaboration is constrained by recurring autoregressive dependencies. The appropriate decomposition depends on the dominant cost: resident model memory, per-token synchronization, context construction, model capability, or shared-server contention. Optimizing a single stage can shift the bottleneck to state transfer or verification. Evaluation should report Time to First Token (TTFT)~\cite{fairway}, Time per Output Token (TPOT), latency, goodput, acceptance and correction costs where relevant, output quality, and resource usage under specified context lengths, concurrency, and network conditions. These considerations extend to multimodal systems, where observation content and arrival rate add interface decisions.

\section{End--Edge--Cloud Split Computing for VLMs}
\label{sec:observation}

\begin{figure}[t]
\centering
 \includegraphics[width=0.8\textwidth]{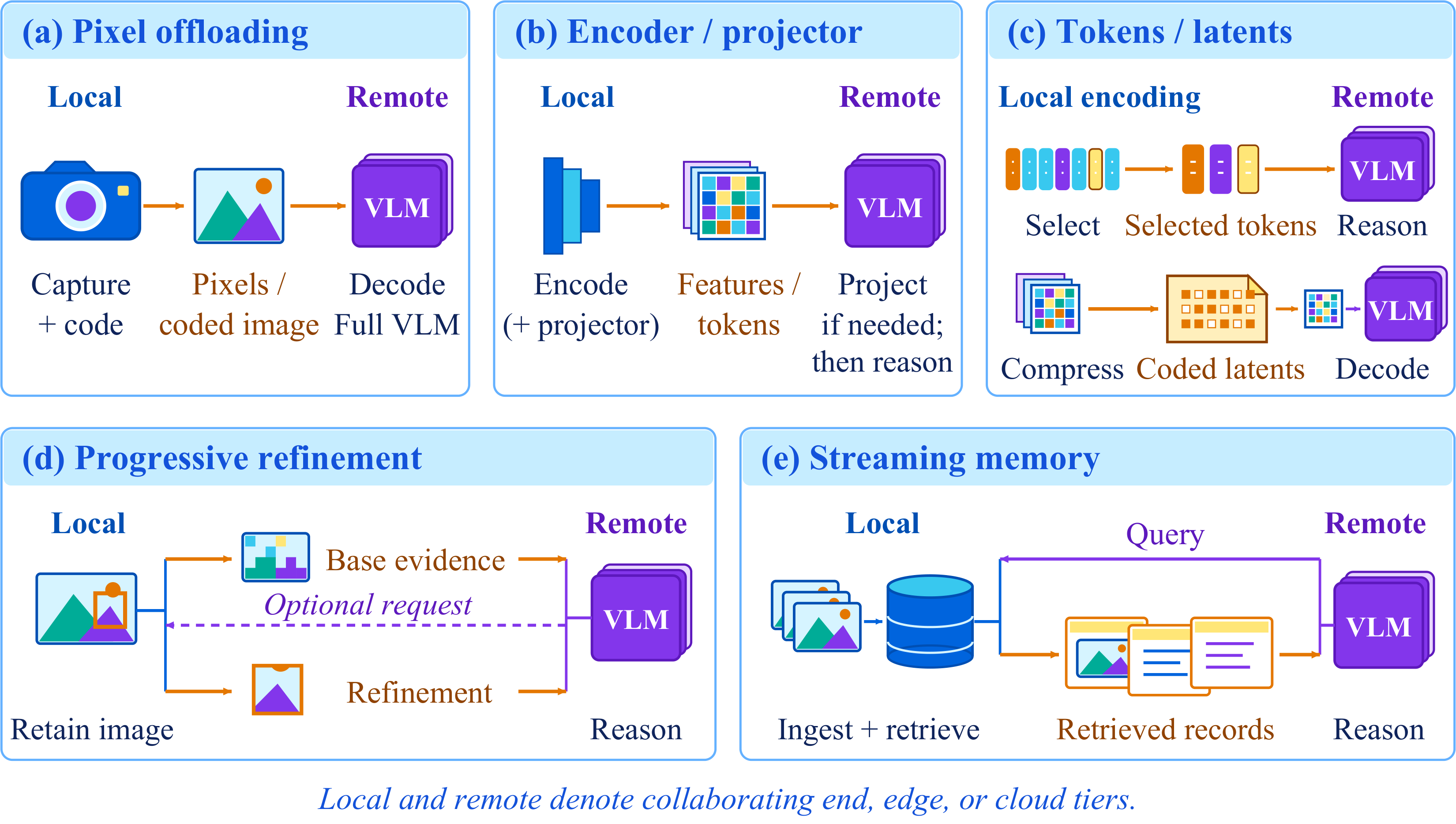}
\caption{Visual information interfaces for distributed VLM inference. Pixels, features, tokens, compressed latents, and retrieved semantic records expose different trade-offs in local processing, communication, downstream context length, and recoverable evidence.}
\label{fig:observation-interface}
\vspace{-4ex}
\end{figure}

VLMs add visual evidence to language processing. In a typical modular architecture, exemplified by LLaVA~\cite{vlm_llava}, a visual encoder extracts features that are projected into a representation consumed by a language backbone. Other systems use different fusion architectures, but the distinction between observation processing and semantic reasoning creates an opportunity to distribute functions. The primary question is not simply which component executes locally, but which information should be communicated to support downstream inference. The optimal representation depends jointly on the task, encoder cost, network characteristics, and the cost of processing the resulting context at the destination. Figure~\ref{fig:observation-interface} and
Table~\ref{tab:vlm-mechanisms} summarize these interfaces
and their trade-offs.

\subsection{Modular Decomposition and Pipeline Scheduling}
Separating visual processing from language generation can exploit heterogeneous computation and pipeline parallelism. The Distributed VLMs system~\cite{distributedvlms25} assigns visual encoding and projection to a lower-tier device and language inference to a central server. Its prototype, built on Jetson devices connected through a gigabit switch, overlaps visual processing for one request with language inference for another, and achieves up to 33\% higher throughput in the evaluated configurations. The mechanism improves utilization across requests rather than removing the dependency between a visual input and its own answer. Azimi et al.~\cite{azimi2026cloudsplit} further show that the preference among onboard, remote, and split VLM execution changes with input resolution and connectivity.

Projector placement can materially affect the boundary cost. If a visual encoder produces $N$ features of dimension $d_v$ and the projector maps them to dimension $d_l$, transferring the corresponding uncompressed tensors at $b$ bits per element requires $Nd_vb/8$ or $Nd_lb/8$ bytes, respectively, assuming unchanged token count. The projector may therefore increase or decrease communication volume. In addition, token selection and compression can change the amount of context processed remotely, coupling communication savings with language inference costs. DistMLLM~\cite{serve_distmllm} considers multimodal stage assignment across heterogeneous workers; its peer and modeled allocation settings inform the scheduling problem without establishing every form of hierarchical deployment.

FloodReasonBench~\cite{bhattacharjya2026floodreasonbench}
characterizes 12 candidate partitions of a hierarchical
TinyViT backbone for distributed VLM reasoning segmentation.
Its non-monotonic intermediate payload sizes and differing
latency and energy costs at comparable task accuracy motivate
joint consideration of backbone architecture, representation
compression, and task requirements.


\subsection{Task-Oriented Representation Selection and Coding}
A VLM need not receive the reconstructed image if a task-relevant representation suffices for reasoning. TOFC~\cite{yuan2025tofc} aggregates visual features and entropy-codes the result. Q-TOFC~\cite{pang2026qtofc} incorporates question relevance into aggregation and uses residual vector quantization with a compensation adapter. It reports a 53.6\% payload reduction over TOFC at comparable average normalized task performance. The two operations differ: aggregation changes the downstream sequence and its information content, while coding changes the bit count of that sequence.

LAST~\cite{deep_last} uses attention from a smaller VLM to identify query-relevant tokens before transfer to a larger model, with diversity-aware selection. The local proxy adds computation, and its relevance signal must transfer to the remote model. AIVD~\cite{deep_aivd} instead uses a lightweight detector to select industrial-object crops for remote description. These approaches differ in semantic abstraction but share a limitation: evidence discarded before remote reasoning cannot generally be recovered without another observation or communication round. TOAU~\cite{deep_toau} illustrates a specialized interface that encodes locally estimated poses as motion tokens for remote action understanding. Its compactness is obtained by restricting the type of information supplied to downstream reasoning.

Channel-aware coding addresses a complementary problem.
FreshLatent~\cite{bhattacharjya2026freshlatent} adapts a
lightweight visual interface to channel corruption while
preserving the spatial grid and freezing the surrounding model.
Under matched 0--18\,dB signal-to-noise ratio (SNR) training,
it recovers 63.5--69.1\% of the heavier joint source--channel
coding (JSCC) baseline's gIoU improvement over the clean-trained
interface at 0\,dB, with substantially lower Jetson encoder cost.
TP-JSCC~\cite{deep_tpjscc} combines visual-token pruning
with SNR-adaptive JSCC for 3D visual question answering (VQA). EMMI~\cite{deep_emmi} compresses fused multimodal features for remote reasoning. These mechanisms illustrate the need to jointly consider evidence selection, channel robustness, and the local cost of producing the representation.

Related methods inform this interface design without directly evaluating split VLM reasoning. Consommé~\cite{deep_consomme} conditions vision-transformer patch merging on a compressed classification token; VLM-CSC~\cite{deep_vlm_csc} and Video TokenCom~\cite{deep_tokencom} use semantic, channel-aware representations for content reconstruction. Reconstruction and downstream reasoning objectives need not preserve the same information. Visual communication methods should therefore be assessed against the actual semantic consumer rather than assuming reconstruction quality establishes task sufficiency.

\subsection{Progressive and Intent-Conditioned Communication}
A fixed payload commits the system to an evidence budget
before transmission. Progressive interfaces allow the
initial communication to be refined when more information
is available or needed. Hsu et al.~\cite{hsu2026progressive}
study progressive semantic communication using incrementally
refinable visual representations. Song and Kim~\cite{song2025collaborative}
instead begin with a thumbnail and use the remote model's
uncertainty to request additional crops. The first mechanism
progressively refines the latent representation, while the
second acquires additional pixel-level evidence. Both expose
a trade-off between avoiding unnecessary data transfer and
introducing additional communication rounds.
AVERY~\cite{bhattacharjya2025avery} uses operator intent
to select between semantic scene understanding (Context)
and pixel-level segmentation (Insight). The latter additionally
transmits compressed segmentation-backbone activations, with
compression adapted to bandwidth and task requirements.
This combines functional decomposition, model partitioning,
and adaptive representation compression.
A central cross-layer issue is whether an additional increment of evidence is useful before the application's deadline. Increasing the transmitted representation can improve inference quality while leaving less time for downstream computation. Conversely, reducing payload can increase observation frequency or make additional queries feasible. Evaluating these interfaces requires both the marginal task value of information and the cost of producing, communicating, and processing it.

\subsection{Collaborative Models and Multimodal Speculation}
Whole-request routing and model collaboration provide alternatives to structural VLM partitioning. INAR-VL~\cite{inarvl26} estimates request-specific quality and execution cost from image and text features and selects among edge and cloud candidates. CoVSpec~\cite{covspec26} instead uses a mobile draft VLM, visual-token reduction, and adaptive remote verification. Routing determines which model should solve a request, whereas speculative collaboration distributes generation and verification within a request. Visual-token pruning in the latter can affect both the local cost and agreement with the target. Neither mechanism can be evaluated from model quality alone; context length, local proxy overhead, verification rounds, and network transfer all influence the realized benefit.

A further form of collaboration uses delayed remote semantic outputs as context rather than as the final response. edgeVLM~\cite{vlm_edgevlm} combines historical guidance from a larger remote VLM with current local VLM inference. This design changes the dependency on the remote model: the end-side response can proceed using an earlier result, subject to the relevance of that result to the current visual state. Such context transfer connects VLM collaboration to the asynchronous execution mechanisms discussed for VLAs in Section~\ref{sec:embodied}.

\subsection{Streaming Perception, Temporal Memory, and Freshness}
Continuous observations create a different operating regime from independent image requests. Repeatedly transmitting or encoding every frame may exceed the available compute or link capacity, particularly when an observation stream is produced independently of query arrival. Earlier video analytics work, including Glimpse~\cite{deep_glimpse}, Reducto~\cite{deep_reducto}, and Chameleon~\cite{deep_chameleon}, established the role of delayed recognition, content-adaptive filtering, and configuration reuse. VLM systems extend these mechanisms to open-ended reasoning and task-dependent evidence requirements.

VaVLM~\cite{deep_vavlm} filters evidence by task and scene characteristics; SwiftReTaKe~\cite{deep_swiftretake} selects additional frames after initial relevance assessment. EdgeCloudAI~\cite{deep_edgecloudai} combines lower-tier convolutional neural network (CNN) filtering with remote VLM analysis on the COSMOS testbed. GHR-VLM~\cite{deep_ghr} segments passenger-related clips using bus-door state and delegates semantic analysis to a backend. Here, the filter determines communication demand and remotely observable events. Transmitted-frame accuracy therefore captures only part of streaming performance.

Temporal memory avoids re-uploading observations. Venus~\cite{deep_venus} constructs lower-tier hierarchical video memory for remote reasoning, CoVStream~\cite{deep_covstream} maintains visual context and an entity graph, and Caption-once, Frames-on-Demand~\cite{deep_cfd} retrieves evidence from an event-level narrative index. Each couples query latency with ingestion, indexing, storage, retrieval, and freshness.

Semantic reuse can also avoid redundant remote queries. MemoVAD~\cite{deep_memovad} combines an anomaly detector with a VLM-verified semantic prototype memory and uses uncertainty and novelty to trigger remote inference. A risk-adaptive driving system~\cite{deep_riskdriving} triggers visual reasoning from traffic context while retaining action validation and emergency behavior locally. Local-only techniques such as VLMCache~\cite{deep_vlmcache}, Shared Context, Separate Engines~\cite{deep_sharedcontext}, StreamAhead~\cite{deep_streamahead}, and FOCUS~\cite{deep_focus} support representation reuse, engine separation, precomputation, and feedback-driven observation selection, respectively. Their contribution to distributed architectures depends on their effects on communication, interference, and cross-tier state synchronization.

The sensing--computing boundary itself is relevant to hierarchical execution. OpenGlass~\cite{deep_openglass} separates wearable sensing from nearby VLM and speech inference, while Dai et al.~\cite{deep_dai} study an interactive streaming service across clients and a server runtime. These systems illustrate the need to include sensing, media transport, speech processing, and output delivery in end-to-end accounting, even when the VLM is not structurally partitioned.


\begin{table}[t]
\caption{Representative VLM interface mechanisms and their coupled compute and communication costs.}
\label{tab:vlm-mechanisms}
\centering\small
\begin{tabular}{p{0.22\linewidth}p{0.30\linewidth}p{0.38\linewidth}}
\toprule
Mechanism & Examples & Principal trade-off \\
\midrule
Structural and modular partitioning
& Distributed VLMs~\cite{distributedvlms25}, TOFC~\cite{yuan2025tofc}, FloodReasonBench~\cite{bhattacharjya2026floodreasonbench}
& Local encoding, backbone architecture, intermediate representation size, pipeline overlap \\

Evidence selection
& LAST~\cite{deep_last}, Q-TOFC~\cite{pang2026qtofc}, AIVD~\cite{deep_aivd}
& Task relevance, proxy cost, downstream context \\

Latent/channel coding
& FreshLatent~\cite{bhattacharjya2026freshlatent}, TP-JSCC~\cite{deep_tpjscc}
& Robustness, communication budget, codec cost \\

Progressive/intent adaptation
& AVERY~\cite{bhattacharjya2025avery}, Hsu et al.~\cite{hsu2026progressive}, Song and Kim~\cite{song2025collaborative}
& Incremental utility, network rounds, delivery deadline \\

Model collaboration
& INAR-VL~\cite{inarvl26}, CoVSpec~\cite{covspec26}, edgeVLM~\cite{vlm_edgevlm}
& Routing, verification, delayed semantic context \\

Temporal memory
& Venus~\cite{deep_venus}, CoVStream~\cite{deep_covstream}, MemoVAD~\cite{deep_memovad}
& Ingestion, reuse, staleness and missed evidence \\
\bottomrule
\end{tabular}
\end{table}

\paragraph{Synthesis.} VLM split computing is distinguished by the coupling of information representation to downstream semantic utility. An interface can save communication by reducing evidence, but may alter task quality, local encoding cost, remote context length, or observation frequency. For streaming perception, one inference's duration can affect which future observations are processed. Evaluation must therefore account for both delivered evidence and missed opportunities, not only observations selected for inference. Section~\ref{sec:evaluation} extends this distinction to mission-level evaluation.

\section{End--Edge--Cloud Split Computing for VLAs}
\label{sec:embodied}

Unlike applications whose model outputs are purely informational, VLA systems generate actions that influence subsequent observations and the system's physical state. Action computation and execution may proceed at different rates. A large semantic model may provide task-level guidance, while a smaller policy or controller processes current observations and produces actions at the endpoint. This separation creates opportunities for hierarchical execution, but also introduces a temporal dependency: an output generated from an observation at one instant may be applied after the robot and environment have changed. Distributed VLA design therefore encompasses the model and representation interfaces as well as the timing and applicability of the resulting actions.

\subsection{VLA Execution and the Temporal Interface}
VLA architectures differ in how they represent and generate actions. Token-based policies, exemplified by RT-2 and OpenVLA~\cite{vla_rt2,vla_openvla}, produce discrete action representations, whereas continuous action experts, exemplified by $\pi_0$~\cite{vla_pi0}, generate trajectories iteratively. Many policies generate a chunk of future actions, amortizing inference across several control periods. For a chunk of $H$ control periods of duration $\Delta$, the nominal execution horizon is $H\Delta$. The usable horizon can be shorter because the state of the environment may deviate from the state anticipated by the policy.

\begin{figure}[t]
\centering
\includegraphics[width=0.8\linewidth]{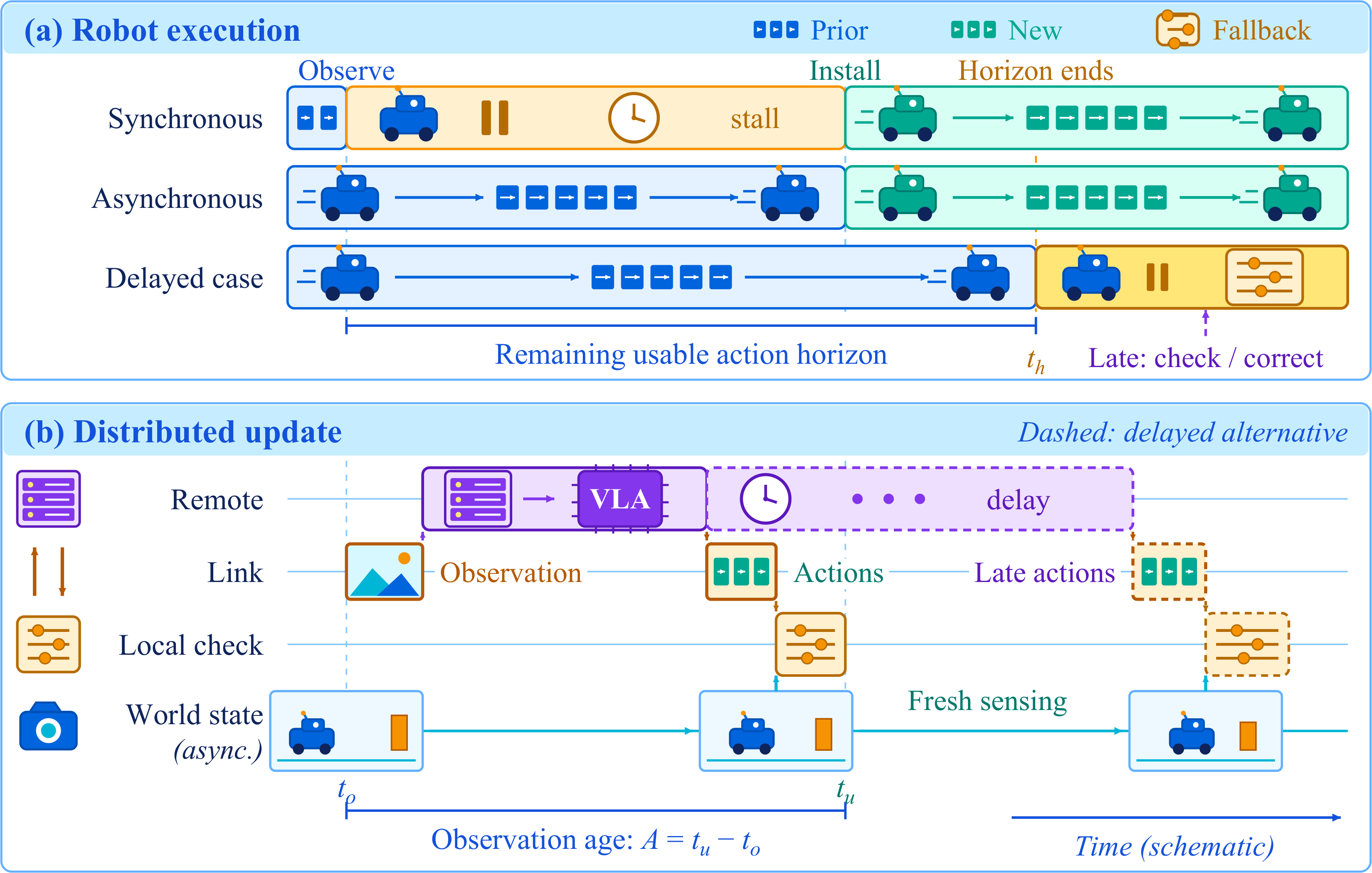}
\caption{Temporal dependencies in distributed VLA execution. The robot executes prior actions while transmitting an observation for remote inference. The next update must arrive before the usable execution horizon expires; otherwise, local correction, fallback, or a new observation may be required.}
\label{fig:action-timeline}
\vspace{-4ex}
\end{figure}

With synchronous (blocking) execution, the robot waits
for a new result before continuing; asynchronous execution can overlap new inference with execution of the preceding chunk. The latter can reduce idle time but introduces observation--action misalignment (Figure~\ref{fig:action-timeline}). If $t_o$ is the observation timestamp and $t_u$ the time the associated output is installed, its age is $A=t_u-t_o$. This quantity includes exposed preprocessing, communication, queueing, inference, and local installation costs. The age of a representation is not itself a sufficient validity condition: an instruction describing a persistent task objective and an obstacle location can have substantially different useful lifetimes.

\subsection{Structural Partitioning and Communication-Aware Perception}
Structural partitioning can reduce on-robot computation and memory while retaining a portion of the VLA locally. RoboECC~\cite{robot_roboecc} profiles model components and hardware costs to select a segmentation point under a remote load budget. It uses a parameter-sharing pool to permit selected partition changes without repeatedly transferring weights. The approach trades runtime placement flexibility against replicated memory. It also illustrates the nonmonotonicity of intermediate activation sizes: moving more layers to the robot need not reduce communication. Sun et al.~\cite{survey_sun2026embodied} examine model placement using Jetson devices and nearby infrastructure over Wi-Fi and 5G, providing additional evidence that network conditions and model structure jointly determine preferable cuts.

ComVLA~\cite{robot_comvla} addresses the observation interface rather than the model cut. It selects language-relevant visual tokens under a channel-dependent transmission budget before remote VLA processing. This couples the communication capacity of each control period to the evidence supplied to the policy. On the LIBERO manipulation benchmark, ComVLA reports 22\% lower compute-side inference latency (excluding transmission) when transmitting 32 rather than 512 tokens, with task success decreasing from 96.9\% to 95.4\% relative to OpenVLA-OFT~\cite{kim2025fine}. RoboECC and ComVLA thus address complementary questions: which computations execute locally and which evidence reaches remote action inference. Combining them requires accounting for local token selection and encoding costs, the remote workload, and the timing and quality of resulting actions.

\subsection{Action Horizons, Replanning, and Local Prediction}
ActECC~\cite{robot_actecc} determines a usable range of a previously generated action chunk using motion-derived indicators, and schedules a new request by comparing its remaining execution time against the predicted end-to-end update delay. The mechanism addresses two coupled quantities: how long the current output remains usable and how long obtaining the successor will take. Requesting an update too early wastes the remaining useful actions, whereas a late request can interrupt execution. The policy is evaluated using LIBERO, hardware measurements, and a physical execution example.

VLA-ULAP~\cite{deepvla_ulap} reduces remote inference by generating intermediate action chunks using a compact local predictor conditioned on current observations, proprioception, and executed action history. Whereas ActECC schedules updates to remotely generated actions, VLA-ULAP delegates part of action generation to a local model. This reduces remote invocations while introducing the possibility of divergence between the local and remote policies. ChunkVLA-AM~\cite{deepvla_chunkam} provides a more direct client--server integration in which a robot executes a remotely produced chunk before requesting another observation-based prediction. Its fixed-workcell evaluation illustrates the importance of task-level outcomes beyond network or model timing alone.

Several local action-timing methods offer mechanisms for distributed systems. 
Real-time chunking (RTC)~\cite{deepvla_rtc} constrains the committed prefix of a newly generated action chunk to support continuity during overlapping inference and execution; training-time RTC~\cite{deepvla_ttrtc} learns delay-conditioned behavior rather than relying on inference-time inpainting. VLASH~\cite{robot_vlash} predicts the future robot state from committed actions to reduce temporal mismatch. A2C2~\cite{deepvla_a2c2} incorporates recent observations for per-step correction, while Adaptive Action Chunking~\cite{deepvla_aac} and PICES~\cite{deepvla_pices} vary the execution horizon using different estimates of action uncertainty or consistency. The common objective is to balance execution continuity and responsiveness; the relevant differences are the information used, whether model training is necessary, and how much extra runtime computation the mechanism introduces. A comparative study of RTC, training-time RTC, VLASH,
and A2C2~\cite{deepvla_asyncstudy} shows that their relative
merits depend on the delay regime, task, and execution
horizon. These local evaluations provide enabling evidence for
distributed execution mechanisms.

\subsection{Asynchronous Semantic Guidance and Reactive Execution}
An alternative to generating all actions remotely is to distribute semantic reasoning and reactive execution. AsyncVLA~\cite{robot_asyncvla} runs a navigation VLA on a remote workstation, with an onboard adapter conditioning action generation on delayed remote features and more recent local visual observations; training accounts for their temporal mismatch. AsyncShield~\cite{robot_asyncshield} geometrically transforms delayed cloud-generated waypoints into the current robot frame using pose history, and an onboard adapter incorporates local LiDAR sensing. The former transmits learned action-related features, whereas the latter communicates explicit spatial guidance. This distinction determines both the information available for correction and the local computation required to interpret it.

CloudEdgeVLA~\cite{robot_cloudedgevla} learns to distribute information by temporal sensitivity. A lightweight vision--action pathway combines the latest task feature from a remote backbone with current observations. Training with paired current and delayed observations encourages the remote pathway to carry relatively persistent task information, while the local pathway recovers state-sensitive information. The robot pilot runs the local path on a workstation, unlike AsyncVLA's and AsyncShield's onboard adapters, a distinction relevant to memory, power, and real-time feasibility on mobile platforms.

These systems handle delayed information in complementary ways: learn a correction from paired observations, transform spatial guidance into a current frame, or learn a temporally persistent representation. None can recover arbitrary unobserved changes. Their effectiveness depends on the guidance type, available recent sensing, local policy capacity, and delay distribution. Acting While Understanding~\cite{deepvla_acting} provides a related semantic--action separation; CT-VAM~\cite{deepvla_ctvam} explores a compact task-conditioned local policy and identifies remote reasoning as a possible extension. These local mechanisms provide building blocks for hierarchical execution.

\subsection{Semantic Planning, Fallback, and Execution Assurance}
The distribution of embodied intelligence need not occur inside a VLA. SayCan~\cite{robot_saycan} provides an architectural precursor through its separation of language-based task reasoning and grounded robotic skills, without itself defining the network placement of these functions. P{\u a}un et al.~\cite{deepvla_semnav} combine local mapping, localization, and motion planning with episodic cloud language reasoning for semantic navigation. Venkatesha et al.~\cite{deepvla_fsd} use speculative collaboration for robot navigation, targeting the reasoning pathway rather than distributing an entire motor policy. A Unitree G1 perception architecture~\cite{deepvla_ahmad} distributes visual understanding over a network, illustrating another separation between semantic perception and physical control. FSR-VLN~\cite{deepvla_fsr} and SFCo-Nav~\cite{deepvla_sfco} use persistent graph state and selective semantic reasoning in navigation; FSR-VLN explicitly places reasoning in the cloud and localization, planning, and control on the robot.

Reliance on remote computation requires an explicit fallback when guidance is missing or inappropriate. A timeout can be handled by continuing an existing chunk, executing a local policy, acquiring additional observations, or stopping, depending on the task and the available safety mechanisms. MemoGuard~\cite{robot_memoguard} provides adjacent evidence on validity-aware episodic action reuse by checking topology, available resources, and prior outcome constraints before invoking fallback reasoning. Its graph-navigation stress test and Jetson measurements illustrate the difference between semantic similarity and present action feasibility. For a distributed embodied system, the same distinction applies to remote guidance and cached actions: an output may remain semantically relevant while violating a current resource or geometric constraint.

Execution assurance differs from model agreement and task success. Empirical metrics characterize only evaluated conditions, whereas formal safety guarantees require explicit properties, environment assumptions, and sensing and actuation bounds. Cross-tier systems should specify the action-validating component and fallback behavior under disconnection or inconsistent state.

\subsection{Robot Serving and Resource Contention}
The feasibility of onboard execution depends on concurrent workloads as well as model latency. Pohland et al.~\cite{robot_offload} compare mobile manipulation workloads across onboard, edge, and cloud resources over Wi-Fi and private 5G. The study highlights how perception, mapping, planning, and control compete for the same device resources. VLA-Perf~\cite{robot_vlaperf}, VLA-HWBench~\cite{robot_vlahwbench}, cross-platform VLA scaling~\cite{deepvla_scaling}, and hardware characterization by Zhou et al.~\cite{robot_xpu} and Jung et al.~\cite{deepvla_beyond} provide analytical or measured insights into stage-specific hardware bottlenecks. Local inference optimizations, including SmolVLA~\cite{deepvla_smol}, ActionFlow~\cite{deepvla_actionflow}, vla.cpp~\cite{deepvla_vlacpp}, Embodied.cpp~\cite{deepvla_embcpp}, EagleVLA~\cite{deepvla_eagle}, and real-time streaming runtimes~\cite{deepvla_stream}, reshape the baseline for evaluating offloading.

Shared robot serving introduces a scheduling problem that differs from conventional token serving: the deadline for a new inference depends partly on the robot's remaining useful execution horizon. Robion~\cite{deepvla_robion} schedules VLM and action-transformer work across serving GPUs using remaining-deadline information. Kairos~\cite{dai2026kairos} coordinates action chunk selection, robot-side execution, batch formation, and edge--cloud routing. It may choose a cloud engine when waiting at the edge costs more than the additional network delay. Armory~\cite{serv_armory} uses estimates of remaining robot execution time to schedule policy batches; ROSA~\cite{serv_rosa} jointly addresses model placement, routing, batching, and per-robot request rates. These systems distinguish the timing of model inference from the timing of robot execution. A model server's maximum request throughput need not maximize the number of timely, usable action updates delivered to a fleet.

These systems differ in evaluation scale and physical evidence (Table~\ref{tab:embodied-systems}). Kairos~\cite{dai2026kairos} studies fleet contention through isolated-robot trace replay and physical stall experiments; Armory evaluates ten physical arms on a nearby GPU, modeling wide-area delays; and ROSA~\cite{serv_rosa} combines a physical robot with larger virtual workloads. These distinctions qualify their reported scalability.


\begin{table}[t]
\caption{Representative VLA and embodied execution mechanisms across end--edge--cloud tiers.}
\label{tab:embodied-systems}
\centering\footnotesize
\begin{tabular}{p{0.18\linewidth}p{0.26\linewidth}p{0.25\linewidth}p{0.21\linewidth}}
\toprule
System & Main distributed function & Boundary or scheduling decision & Evidence \\
\midrule
RoboECC~\cite{robot_roboecc} 
& Model segmentation 
& Activations; adaptive cut 
& Hardware and robot evaluation \\

ComVLA~\cite{robot_comvla} 
& Visual selection and action inference 
& Channel-dependent tokens 
& LIBERO; emulated channel budgets \\

ActECC~\cite{robot_actecc} 
& Chunk execution and replanning 
& Usable action horizon; request timing 
& LIBERO; hardware measurements; robot demonstration \\

VLA-ULAP~\cite{deepvla_ulap} 
& Local and remote action generation 
& Local intermediate action chunks 
& Simulation; physical trials \\

AsyncVLA~\cite{robot_asyncvla} 
& Remote guidance and onboard reaction 
& Delayed features; recent images 
& Physical robot navigation \\

AsyncShield~\cite{robot_asyncshield} 
& Remote intent and onboard adaptation 
& Waypoints; pose and LiDAR 
& Simulation; physical trials \\

CloudEdgeVLA~\cite{robot_cloudedgevla} 
& Remote task features and local action generation 
& Delayed features; current image 
& Simulation; workstation-based robot evaluation \\

Kairos~\cite{dai2026kairos} 
& Robot-aware edge--cloud serving 
& Action horizon; tier selection; batching 
& Trace replay; physical robot stall tests \\

Armory~\cite{serv_armory} 
& Shared robotic policy serving 
& Execution-aware batch scheduling 
& Multi-robot physical testbed \\

ROSA~\cite{serv_rosa} 
& Shared robotic foundation model serving 
& Model placement; routing; batching; request rate 
& Physical and virtual robots \\
\bottomrule
\end{tabular}
\vspace{-3ex}
\end{table}

\paragraph{Synthesis.} VLAs couple model inference to the temporal evolution of physical execution. An appropriate split must preserve access to recent observations and coordinate remote updates with the useful lifetime of actions or semantic guidance. VLALagBench~\cite{deepvla_lagbench} shows that task success depends on policy, target motion, and inference delay. Evaluation should report installed-output latency and age, action discontinuities, request frequency, physical task outcomes, and resource consumption. For mobile platforms, current inference cost can affect future evidence acquisition. This motivates application-level evaluation rather than isolated inference measurements.

\section{End--Edge--Cloud Split Computing for Agentic AI}
\label{sec:agentic}

\begin{figure}[t]
\centering
\includegraphics[width=0.8\linewidth]{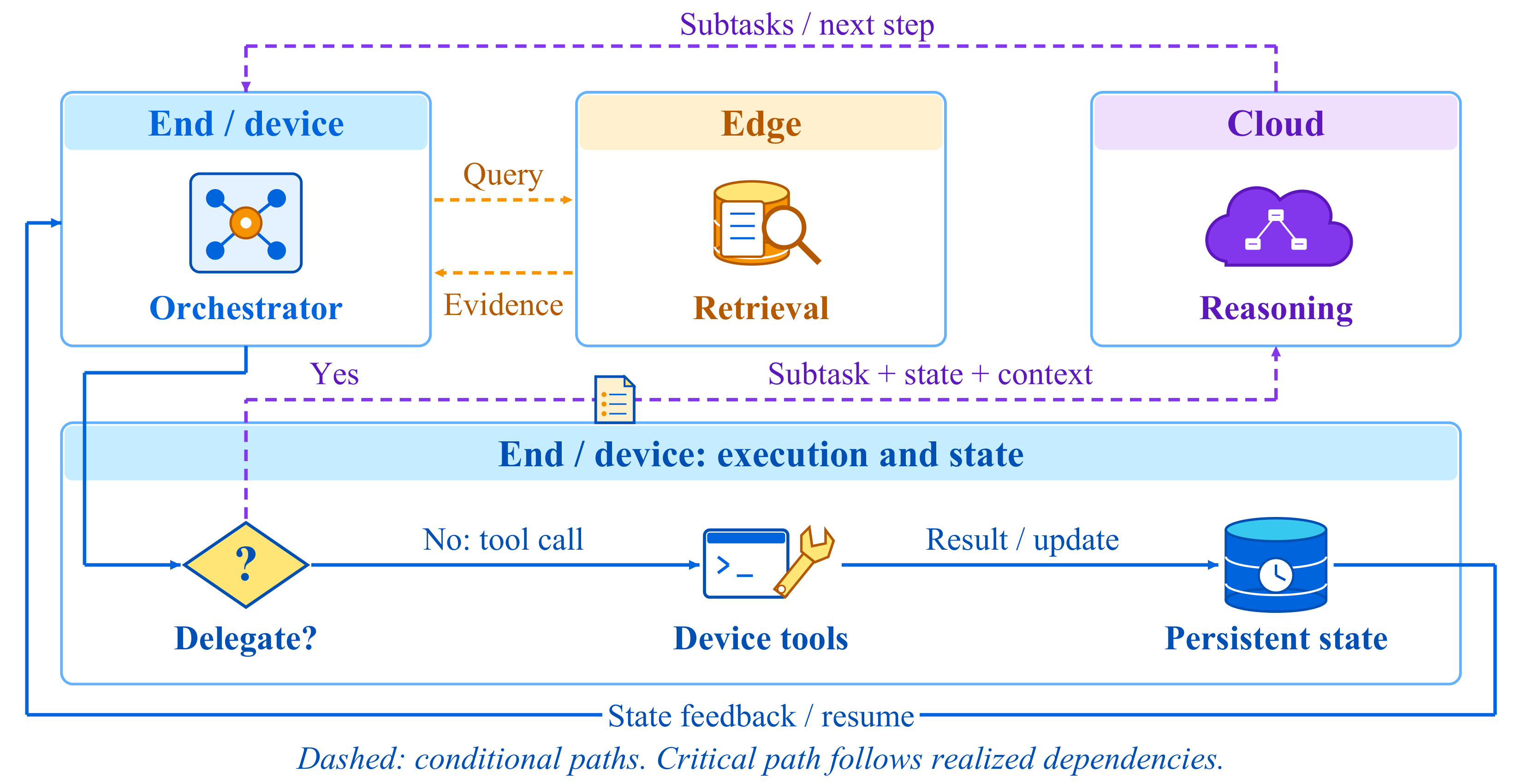}
\caption{Hierarchical agentic execution. A task may traverse multiple computing tiers as reasoning produces subtasks, tool calls update state, and the runtime delegates difficult steps. Unlike a fixed model partition, the execution path and information dependencies may be determined by intermediate outcomes.}
\label{fig:agentic-workflow}
\vspace{-10pt}
\end{figure}

Agentic AI introduces a unit of distribution beyond individual inference requests. We use the term for systems in which one or more models participate in iterative execution involving reasoning, tool use, and feedback from intermediate outcomes, as in ReAct~\cite{agent_react}, and potentially task decomposition and memory. Agents may use LLMs, VLMs, or VLAs and therefore are not a separate model family. Their distinguishing systems characteristic is that operation sequences and dependencies can emerge at runtime. A single user task may invoke models repeatedly, execute tools at different locations, modify persistent state, and revise a plan after observing a previous step's outcome. Hierarchical execution must consequently coordinate operation trajectories rather than optimize each invocation independently (Figure~\ref{fig:agentic-workflow}; Table~\ref{tab:agentic-mechanisms}).


\subsection{Task Decomposition and Collaborative Reasoning}
Workflow-level decomposition allocates portions of a task
rather than layers of a neural network. PICE~\cite{deep_pice} uses cloud-generated answer sketches to coordinate parallel elaboration by smaller models. Minions~\cite{deep_minions} delegates document-processing subtasks to an on-device model and returns intermediate findings for cloud synthesis. These approaches retain different portions of the reasoning workload near local resources: PICE emphasizes parallel expansion of semantic components, whereas Minions exploits data locality and selective communication. Both establish that the result of a distributed computation can be a semantic intermediate rather than an activation tensor.

Division-of-Thoughts~\cite{agent_dot} decomposes queries, constructs subtask dependencies, and assigns work to small local or stronger remote models according to estimated difficulty. HybridFlow~\cite{deep_hybridflow} similarly represents subtasks using a dependency graph and routes ready tasks with an online benefit--cost policy under latency and token budgets. Its decomposition exposes concurrency, but the benefits depend on the quality of the generated task graph and the context shared between dependent operations. More generally, assigning several agents to different resources does not ensure parallel execution: data dependencies, tool availability, and final aggregation can serialize a nominally parallel workflow. A decomposition policy must account for the cost of constructing and coordinating the subtasks, not only their individual inference costs.

\subsection{Dynamic Delegation and Agent Trajectory Migration}
The need for larger-model reasoning can vary across the steps of a task. EdgeWise~\cite{deep_edgewise} studies selective cloud delegation in long-horizon execution, training a local model to identify steps that benefit from stronger remote reasoning. Its reported evaluation includes software and terminal tasks and a local workstation deployment. Think Short, Defer Smart, Act, and Repeat (TSDS)~\cite{deep_tsds} combines local reasoning-budget control with calibrated deferral. These methods emphasize decisions at the step level, where the agent can use observations obtained during execution rather than predict the difficulty of an entire task at its outset.

CE-Agent~\cite{agent_ceagent} considers a different migration boundary. It monitors local generation uncertainty and tool failures, compacts accumulated context, and delegates the remaining trajectory when local execution becomes unsuitable. It also incorporates an offline or periodic cloud-assisted model adaptation loop; we focus on its runtime migration. Delegating a single step and transferring responsibility for the remaining trajectory have distinct costs. The former requires an interface for reintegrating remote results into locally managed state; the latter requires preserving sufficient execution history to continue remotely without losing progress or repeating completed operations.

EC2-Bench~\cite{agent_ec2bench} provides a benchmark for comparing such collaboration patterns over executable digital-workspace tasks. Its findings indicate that the preferred delegation strategy depends on the capability of the local model and that similar task performance can coexist with different exposure of private information. The implication is that execution quality, cloud invocation frequency, and data exposure are properties of the entire trajectory rather than independent per-call objectives. A delegation decision may reduce the immediate inference cost but increase the probability of subsequent errors, retries, or additional remote calls.

\subsection{Distributed Memory, Context, and Tool Locality}
An agent's execution state extends beyond the KV cache. It can include the current plan, intermediate results, tool outputs, retrieved documents, user preferences, and episodic history. These objects may persist across model invocations or tasks and may be shared by multiple agents. Their representation and location determine the cost of constructing context, the information exposed to other tiers, and the feasibility of resuming execution after delegation or failure.

CORE~\cite{agent_core} illustrates this coupling in mobile UI agents. It uses local and remote models to coordinate planning and decision-making while selecting relevant UI regions for cloud processing. The communication decision therefore depends on the current task and the local interpretation of the interface, rather than sending an entire screen at every step. Its reduction in exposed UI information is specific to the evaluated representation and access policy, illustrating a broader systems opportunity to communicate only the state necessary for a delegated decision.

Distributed retrieval mechanisms provide complementary tools for context construction. EACO-RAG~\cite{agent_eacorag} studies tiered language model deployment with edge-assisted retrieval and adaptive knowledge updates, while DGRAG~\cite{agent_dgrag} organizes local knowledge into graphs and uses summaries for global indexing and selective escalation. These are retrieval architectures that can support agentic memory rather than demonstrations of complete distributed agent trajectories. They nevertheless establish important design decisions concerning where knowledge is indexed, when updates propagate, and what information is accessible to a remote reasoner. A distributed agent can use these mechanisms to separate local evidence retrieval from remote inference, but it must still resolve provenance, staleness, access control, and the consistency of memory updates.

Tool placement introduces additional constraints. 
Device-resident applications, sensors, or actuators may be accessible only near the endpoint, whereas cloud search or specialized services may execute remotely. A tool call can expose data and change the state of an external system; retrying failed inference is therefore not equivalent to repeating a tool operation with side effects. A runtime should distinguish speculative reasoning from committed tool execution and retain enough state to avoid unnecessary or inconsistent actions after migration. These requirements connect agentic orchestration to distributed systems concepts of state ownership, idempotency, and recovery.

\subsection{Multi-Agent Scheduling and Resource Management}
Liang et al.~\cite{agent_graphsched} study dependency-aware
scheduling across simulated edge--cloud infrastructure
with heterogeneous resources and topology-dependent
communication. Song et al.~\cite{agent_multillm} formulate
agent selection and resource allocation for serial and
parallel workflows, incorporating latency and quality
constraints and retry behavior. The latter studies scheduling
within edge infrastructure, providing complementary
resource-allocation mechanisms for hierarchical systems. The common question is how to map a workflow to resources while accounting for both inter-agent dependencies and the probability of successful task execution.

Existing agent-serving work establishes useful abstractions for this problem. Parrot~\cite{agent_parrot} represents inputs and outputs passed
between LLM calls as ``semantic variables'', exposing their data
dependencies to the serving system for application-level optimization. Agentix~\cite{agent_agentix} uses program-level context to schedule model calls across agent workloads. These are primarily serving mechanisms rather than end--edge--cloud deployments, but they motivate exposing workflow dependencies to a distributed scheduler instead of treating all calls as independent requests. EdgeAgent~\cite{agent_edgeagent} addresses the complementary local execution problem: agentic workloads on unified-memory CPU--GPU architectures exhibit memory contention, variable generation difficulty, and tool-induced stalls. Its local runtime illustrates why delegating computation to an endpoint must account for microarchitectural resource pressure and the irregularity of agent execution.

AgentWare~\cite{agent_agentware} targets deployment and observability of distributed agent components across heterogeneous infrastructure. Its lifecycle perspective complements the inference and scheduling mechanisms above. An orchestration framework requires an execution trace that relates model invocations and tool calls to the responsible agent, resource allocation, network exchange, and application outcome. Such telemetry can support the identification of bottlenecks and the attribution of failures to reasoning, tool execution, resource contention, or communication.

\subsection{From Digital to Embodied Agentic Execution}
Digital and embodied agents share requirements for dynamic delegation, memory management, and dependency-aware scheduling. Embodied agents add physical execution dependencies that can change the utility of a delayed reasoning result. A robot may need to continue moving, avoid obstacles, or collect time-sensitive evidence while a remote agent computes a plan, so its local action pathway cannot necessarily wait for remote reasoning to complete. Hierarchical planning and reactive control (Section~\ref{sec:embodied}) provide architectural foundations for this separation, while dynamic agentic delegation determines which reasoning operations warrant remote assistance.

The opportunity is to coordinate the granularity and timing of reasoning with physical task requirements. A longer reasoning sequence may improve a plan but leave less time for executing it, while a local decision can preserve responsiveness but reduce semantic capability. Similarly, a remote model may require additional observations, which consume both communication resources and physical time. Existing evidence from digital agent benchmarks should not be assumed to transfer unchanged to mobile robotics. Evaluating the combined agent--robot system requires tracing reasoning and tool decisions through to physical behavior and application requirements.

\begin{table}[t]
\caption{Representative agentic collaboration mechanisms and their execution boundaries. Adjacent local, retrieval, and datacenter systems are distinguished from direct collaborative agent architectures.}
\label{tab:agentic-mechanisms}
\centering\footnotesize
\begin{tabular}{p{0.22\linewidth}p{0.28\linewidth}p{0.40\linewidth}}
\toprule
System or group & Main mechanism & Classification / evaluation focus \\
\midrule
Minions~\cite{deep_minions} / PICE~\cite{deep_pice}
& Semantic subtasks, answer sketch
& Collaborative reasoning; task quality and cost \\

HybridFlow~\cite{deep_hybridflow}
& Graph-based subtask routing
& Edge--cloud workflow allocation \\

EdgeWise~\cite{deep_edgewise} / TSDS~\cite{deep_tsds}
& Step-level delegation
& Local reasoning with selective remote help \\

CE-Agent~\cite{agent_ceagent}
& Mid-trajectory migration
& Multi-step tasks; context transfer \\

CORE~\cite{agent_core}
& UI-aware collaborative decisions
& Mobile agents; selective information exposure \\

EC2-Bench~\cite{agent_ec2bench}
& Trajectory-level evaluation
& Digital-workspace tasks; resource use and privacy \\

EACO-RAG~\cite{agent_eacorag} / DGRAG~\cite{agent_dgrag}
& Distributed retrieval
& Enabling memory and knowledge interfaces \\

Liang et al.~\cite{agent_graphsched}; Song et al.~\cite{agent_multillm}
& Agent and task scheduling
& Resource, dependency and reliability constraints \\

Parrot~\cite{agent_parrot} / Agentix~\cite{agent_agentix} / EdgeAgent~\cite{agent_edgeagent}
& Workflow-aware serving
& Adjacent serving and local runtime mechanisms \\

AgentWare~\cite{agent_agentware}
& Agent deployment and telemetry
& Distributed infrastructure lifecycle \\
\bottomrule
\end{tabular}
\vspace{-3ex}
\end{table}


\paragraph{Synthesis.} Agentic workloads expand split computing from static execution graphs to trajectories whose structure, state, and resource demands depend on intermediate outcomes. The primary trade-off is no longer only between the computation and communication of a single inference. It also includes the value of a delegated reasoning step, the cost of preserving task state, and the effect of a decision on future operations. Task completion, trajectory cost, number and type of remote calls, state transfers, recovery behavior, and information exposure are therefore necessary complements to per-inference latency and model accuracy.

\section{Cross-Layer Adaptive Orchestration and Comparative Evaluation}
\label{sec:evaluation}

The preceding sections identify distinct mechanisms for distributing LLM, VLM, VLA, and agentic workloads. Although the granularity and timing of their dependencies differ, the same fundamental design decisions recur: computation placement, information representation, persistent-state management, and execution coordination. We now synthesize their interactions and how they should be evaluated under heterogeneous hardware, dynamic connectivity, and application requirements.

\subsection{Cross-Layer Dependencies and Runtime Decisions}
The runtime configuration variables of Section~\ref{sec:taxonomy} are coupled through the workload and available resources. A structural partition determines the model weights, activations, and KV state resident at each tier; a representation policy, the payload and computational workload of the encoder and downstream model; and a scheduling policy, the exposed latency of these operations and their interference with other tasks. Changing model or agent placement may invalidate cached state or require reconstructing context, while changing a reasoning budget or action horizon can affect subsequent task decisions. The resulting optimization space is generally not separable.

In VLM systems, for example, transmitting fewer visual tokens can decrease communication and remote prefill cost, but a local relevance model can contend with sensing and control for the same accelerator. Increasing the token budget can improve evidence for reasoning but delay the next observation. In speculative LLM inference, increasing draft length can reduce verification rounds when acceptance remains high, but may increase memory and rejected work. In agentic execution, moving a difficult reasoning step to the cloud can shorten one local computation while increasing context transfer and changing the number of future invocations. In VLAs, increasing the action horizon can amortize inference and communication while limiting feedback-driven correction. In each case, a decision at one layer changes another's operating conditions.

Runtime adaptation requires distinguishing the timescales of these decisions. Model residency and cache placement may change relatively infrequently because they involve substantial setup or transfer costs. Request routing and representation selection can operate at finer granularity. Draft lengths, agent step delegation, and action update timing may change within a single trajectory. A joint policy need not make every decision at the same rate; rather, it should account for how a slower configuration constrains the choices available to faster runtime mechanisms.

\subsection{State, Reconfiguration, and Failure Recovery}
State imposes an important distinction between selecting a configuration and transitioning to it. Let $C_{\mathrm{switch}}(x,x')$ denote the additional cost cost of moving from runtime configuration $x$ to $x'$, including model loading, context migration or recomputation, queue draining, state validation, and interruption of ongoing work. If an adaptation reduces subsequent execution cost by an estimated amount $\Delta C$ over its expected residence interval, a purely cost-based transition is beneficial only if the accumulated saving exceeds the transition cost. In practice, the decision must also satisfy task quality and timing constraints and account for uncertainty in how long the new conditions persist.

A recurring trade-off is transfer versus recomputation. For a reusable state object of size $S$, a first-order fetch cost includes lookup, serialization, transfer, and installation, whereas recomputation consumes local resources and time. Fetching is preferable in latency only if the state is compatible and the exposed fetch cost is smaller than the recomputation cost. Its energy and memory trade-offs may differ. State reuse in language inference, visual memory, and agent workflows shares this accounting principle, but validity conditions differ: KV state is coupled to model execution, visual state to observations and queries, and episodic state to the task and environment. For physical execution, a stale or inconsistent state may require new sensing rather than reconstruction.

Distributed execution additionally creates failure boundaries. A cloud timeout can leave a partial token prefix, an incomplete tool operation, or a robot executing an outdated action. Recovery mechanisms must therefore be matched to the semantics of the interrupted computation. Retry and rollback are useful for tentative inference; side-effecting tool operations require tracking completed actions; and physical actions may be irreversible. The endpoint's ability to continue under intermittent connectivity is consequently a property of the overall execution architecture and available fallback functions, rather than of the network alone.

\subsection{Security, Privacy, and Trust Across Tiers}
Hierarchical computing can retain some sensitive data near its source, but intermediate representations and state may still disclose information. Work on endpoint preprocessing and authenticated cache operations~\cite{deep_privacy} combines split execution with protection mechanisms. Adjacent studies demonstrate leakage through local hardware-cache observations~\cite{gao2025llmcacheattack}, token-length patterns in encrypted inference traffic~\cite{li2026promptecho}, and integrity risks from reused KV chunks~\cite{zhang2026hijackkv}. They assume different threat models and do not establish the same vulnerability across architectures.

Agentic collaboration adds access to device-resident tools and records as well as persistent memory shared across operations. An information interface should identify which data are accessible to each tier, how retrieved state is authenticated or isolated, and whether a delegated operation has authority to invoke a tool. The effectiveness of privacy mechanisms should be evaluated against a stated adversary, the information visible at each boundary, and the overhead required for protection. Similarly, trust in a remote model does not establish the physical validity of a returned action. Execution assurance requires constraints appropriate to the actual task and platform.

\subsection{Evaluation Across Model, System, Workflow, and Application Levels}

Earlier embedded robotics benchmarking, exemplified by
MAVBench~\cite{robot_mavbench}, motivates accounting for the
interaction of computing, power, and physical operation.
Hardware measurements, network emulation, simulation, and
trace replay expose complementary aspects of this interaction.

We distinguish four evaluation levels: model-level quality, system-level computational and communication costs, workflow-level execution and recovery, and application-level requirement fulfillment. The latter encompasses interactive response objectives, task completion, and physical mission outcomes, depending on the workload. Reported improvements must be interpreted with respect to the evaluation level, measurement boundary, baseline, and deployment assumptions.

EmbodiedIntentBench~\cite{robot_embodiedintent} illustrates
the coupling between computation and observation opportunities
through resource-accounted replay of simulated UAV missions.
In one experiment, a configuration with 87.5\% offline target
recall completes only one of sixteen mission conditions,
whereas another with 78.5\% recall completes fourteen.
Similarly, EC2-Bench~\cite{agent_ec2bench} evaluates digital
agent collaboration at the trajectory level, accounting for
task completion, resource usage, and information exposure.
These benchmarks motivate evaluation beyond individual
model invocations.

\begin{table}[t]
\caption{Recommended reporting dimensions for evaluating hierarchical inference and agentic execution.}
\label{tab:evaluation}
\centering\footnotesize
\begin{tabular}{p{0.18\linewidth}p{0.35\linewidth}p{0.37\linewidth}}
\toprule
Dimension & Common reporting requirements & Workload-specific additions \\
\midrule
Workload and quality & Model/version, precision, task, baseline, quality metric & Prompt/output length; video arrival rate; action horizon; agent task length \\
Deployment & Hardware, power mode, resident models/state, tier roles & Onboard versus workstation; shared-server capacity; tool locality \\
Communication & Bidirectional bytes, transfer frequency, RTT, bandwidth, loss, measurement method & Activation or KV transfer; visual payload; delegation context; action update \\
Execution & Stage and end-to-end latency, tails, concurrency, switching overhead & TTFT/TPOT; ingestion; action age; workflow critical path \\
Resource usage & Per-tier memory, power/energy boundary, shared-resource interference & KV footprint; codec/encoder cost; sensing/control contention; retries \\
Application outcome & Task quality, completion, requirement satisfaction, failure attribution & Evidence freshness and coverage; execution continuity; mission success \\
Evidence & Physical measurements, emulation, simulation, replay, analytical assumptions & Real robot or virtual fleet; measured radio or modeled path; stored versus live predictions \\
\bottomrule
\end{tabular}
\end{table}

Table~\ref{tab:evaluation} summarizes the reporting requirements. A fair comparison should include feasible local-only and remote-only execution, static configurations, and relevant adaptive or local-acceleration baselines. It should also state which parts of the execution path are measured and which are modeled. In particular, device energy is not whole-system energy unless network and server costs are included, remote call counts are not equivalent to total inference cost, and an improvement in mean latency does not establish that timing constraints are consistently met.

\subsection{Common Design Principles and Workload-Specific Trade-offs}
The literature supports several common design principles. First, the preferred unit of distribution depends on the dominant dependency of the workload. Layer-level partitioning is useful when model capacity is limiting, while phase or model-level collaboration can avoid recurring transfers of intermediate activations. For visual workloads, representation selection can be as consequential as model placement. For agents, the critical boundary may be a subtask or a transfer of execution responsibility. For embodied systems, the lifetime of a useful result can determine the appropriate coordination timescale. Common orchestration mechanisms also recur across workload
classes. Speculative execution appears in language
generation~\cite{llm_dssd}, multimodal inference~\cite{covspec26},
and embodied reasoning~\cite{deepvla_fsd, das2026asyncmixvla}, whereas
asynchronous execution supports streaming visual
understanding~\cite{vlm_edgevlm} and physical
control~\cite{robot_asyncshield,robot_asyncvla}.
These mechanisms operate over different information
interfaces and execution-state dependencies, leading
to workload-specific systems trade-offs.

Second, reducing communication does not necessarily improve end-to-end performance. Compression, caching, local drafting, and semantic filtering introduce source-side computation and state that can interfere with other workloads. Third, more capable remote reasoning is not necessarily preferable if its output arrives too late, requires disproportionate context transfer, or adversely alters subsequent workload. Finally, adaptation must account for transition cost and validity, not only steady-state performance. These principles inform the following research directions.

\section{Open Challenges and Emerging Research Directions}
\label{sec:challenges}

\noindent\textbf{Adaptive Decomposition and Reasoning.} Existing split-computing systems expose predetermined partitions, representation configurations, or delegation mechanisms. Agentic execution adds flexibility because dependencies may emerge at runtime. An open challenge is to jointly determine which functions to execute, approximate, reuse, or delegate, and the reasoning and verification each warrants. Such decisions should distinguish computational difficulty from application-level importance and urgency while accounting for decomposition and coordination overhead.

\smallskip
\noindent\textbf{Semantic Communication and Distributed State.} Cross-tier interfaces must preserve downstream-relevant information under resource and communication constraints. In agentic and embodied systems, these requirements may evolve during execution. Opportunities include progressive refinement, task-conditioned representation selection, and joint placement of computation and persistent state. These mechanisms must account for state compatibility, freshness, synchronization, provenance, and context transfer or reconstruction costs across heterogeneous models.

\smallskip
\noindent\textbf{Temporally Consistent Embodied Execution.}
Asynchronous execution introduces dependencies between past
observations and the evolving physical environment. Distributed
architectures should expose the timestamps, spatial reference
frames, and useful lifetimes of remotely generated guidance.
Local mechanisms must determine when such information can be
reused, corrected, or rejected under changing physical conditions
and intermittent connectivity. The objective is to preserve
execution continuity and action validity rather than merely
hide inference latency.

\smallskip
\noindent\textbf{Cross-Layer Co-Design and Resilient Orchestration.}
Placement and scheduling must account for heterogeneous accelerators, memory contention, power constraints, and network dynamics. Opportunities include hardware-aware engine assignment, memory-bandwidth-aware scheduling, adaptive power management, and joint computation--communication orchestration. Shared infrastructure further introduces multi-tenant contention, heterogeneous deadlines, and partial system failures, motivating resource reservation, admission control, and graceful degradation.

\smallskip
\noindent\textbf{Application-Centric Evaluation.}
Evaluation must connect model and system characteristics to workflow and application outcomes, as EC2-Bench~\cite{agent_ec2bench} and EmbodiedIntentBench~\cite{robot_embodiedintent} illustrate for digital and physical execution. Reproducible benchmarks should incorporate heterogeneous hardware, network variation, resource contention, and causal dependencies, with explicit requirements, comparable baselines, stage-level instrumentation, and failure attribution.

\section{Conclusion}
\label{sec:conclusion}
End--edge--cloud split computing is expanding from partitioning neural network computation to coordinating the execution of perception, reasoning, memory, tools, and action. This survey examined the architectural and runtime mechanisms underlying LLM, VLM, VLA, and agentic systems through a common taxonomy of decomposition, deployment and interfaces, and orchestration. The analysis identifies recurring cross-layer dependencies among computation, information representation, persistent state, communication, and execution timing, while distinguishing the workload-specific requirements of autoregressive generation, multimodal perception, dynamic agent trajectories, and physical execution. The effectiveness of hierarchical collaboration ultimately depends on how these mechanisms are coordinated under heterogeneous resource conditions and how their coupled effects manifest in application outcomes. This perspective motivates adaptive end--edge--cloud systems that optimize not only the distribution of computation, but also the information and execution dependencies through which distributed intelligence is realized.

\bibliographystyle{unsrt}
\bibliography{references}
\end{document}